\documentclass[a4paper,onecolumn,allowtoday]{quantumarticle}
\pdfoutput=1

\usepackage{silence}
\usepackage{amsmath,amssymb,amsthm}
\usepackage{mathtools}
\usepackage{graphicx}
\usepackage{physics}
\usepackage[hyphens]{url}
\usepackage{hyperref}
\usepackage{microtype}
\usepackage{booktabs}
\usepackage{algorithm}
\usepackage{algpseudocode}
\usepackage{subcaption}
\usepackage{xcolor}
\usepackage{enumitem}
\usepackage{booktabs,tabularx,array}
\usepackage{multirow}
\usepackage{float}
\usepackage{ulem}
\usepackage[numbers,sort&compress]{natbib}

\newtheorem{theorem}{Theorem}

\newtheorem{definition}[theorem]{Definition}

\newcommand{\E}{\mathbb{E}}
\newcommand{\Var}{\mathrm{Var}}
\newcommand{\Prob}{\mathbb{P}}
\newcommand{\Normal}{\mathcal{N}}
\newcommand{\Txeb}{T_{\mathrm{LXEB}}}
\newcommand{\Tlog}{T_{\mathrm{Log}}}
\newcommand{\Tscore}{T_{\mathrm{Score}}}
\newcommand{\Twald}{T_{\mathrm{Wald}}}
\newcommand{\Tglrt}{T_{\mathrm{GLRT}}}

\newcommand{\phihat}{\hat{\varphi}}
\newcommand{\phiml}{\hat{\varphi}_{\mathrm{MLE}}}
\newcommand{\philxeb}{\hat{\varphi}_{\mathrm{LXEB}}}
\newcommand{\philog}{\hat{\varphi}_{\mathrm{Log}}}
\newcommand{\FI}{\mathcal{I}}
\newcommand{\iid}{\overset{\text{i.i.d.}}{\sim}}

\graphicspath{{figures/}}
\begin{document}

\title{Beyond LXEB: Likelihood-Based Tests for Certified Randomness from Random Circuit Sampling}

\author{Dongwei Shi}
\thanks{Dongwei Shi and Ruiqian Su contributed equally to this work.}
\affiliation{Department of Industrial and Systems Engineering, Lehigh University, Bethlehem, PA 18015, USA}
\email{dos222@lehigh.edu}

\author{Ruiqian Su}
\thanks{Dongwei Shi and Ruiqian Su contributed equally to this work.}
\affiliation{Department of Mathematics, Lehigh University, Bethlehem, PA 18015, USA}
\email{rus322@lehigh.edu}

\author{Jing Lei}
\affiliation{Department of Statistics and Data Science, Carnegie Mellon University, Pittsburgh, PA 15213, USA}
\email{jinglei@andrew.cmu.edu}

\author{Xiu Yang}
\thanks{Corresponding author.}
\affiliation{Department of Industrial and Systems Engineering, Lehigh University, Bethlehem, PA 18015, USA}
\email{xiy518@lehigh.edu}

\date{December 28, 2026}

\begin{abstract}
Certified randomness based on random circuit sampling (RCS) is among the early applications of quantum computing to demonstrate practical utility, but the high cost of classical verification makes verified samples a scarce resource. 
In this work, we develop likelihood-based tests that reduce the number of verified samples needed to distinguish an honest server from an adversary that mixes quantum samples with classically simulated ones. 
We compare these tests with the standard linear cross-entropy benchmarking and provide strong theoretical and numerical evidence that they require fewer verified samples at the same error rates. 
We further confirm this advantage using publicly available data from a certified randomness experiment on quantum hardware~\cite{liu2025certified}.
\end{abstract}

\maketitle

\section{Introduction}
\label{sec:intro}

Random circuit sampling (RCS) played an important role in early demonstrations of quantum advantage~\cite{arute2019quantum,boixo2018characterizing}. In an RCS experiment, a quantum processor runs a circuit drawn from a random circuit ensemble and returns bitstrings from the circuit's output distribution. Sampling from this distribution is computationally difficult for classical computers. To quantify the quality of these samples, cross-entropy benchmarking (XEB) was introduced by Boixo et al.~\cite{boixo2018characterizing} in a logarithmic form, and its linear version, linear cross-entropy benchmarking (LXEB), was introduced by Arute et al.~\cite{arute2019quantum}. LXEB compares the average ideal output probability of the observed bitstrings with the value expected under uniform sampling. Under commonly used noise models, LXEB can be interpreted as an estimator of circuit fidelity~\cite{arute2019quantum,dalzell2024random}. Its simplicity and interpretability have made LXEB a standard tool for characterizing RCS experiments, including hardware benchmarking~\cite{arute2019quantum}, studies of computational phase transitions~\cite{morvan2024phase}, and analyses of spoofing strategies~\cite{gao2024spoofing}.

More recently, the difficulty of simulating RCS on a
classical computer has been leveraged to certify
randomness~\cite{aaronson2023certified}. Certified randomness aims to
guarantee that the outputs of a random-number generation process contain
genuine randomness even when the server producing them is untrusted. In
the protocol, the client uses a short random seed to specify
pseudorandom RCS challenge circuits and sends their descriptions to the
server. The server runs the circuits and returns the resulting
bitstrings within a short time limit. To evaluate the server's response,
the client computes the LXEB score of the returned bitstrings. Assuming
that achieving a high LXEB score within this time limit is
very difficult even for the most powerful supercomputers, a
sufficiently high score certifies a positive lower bound on the
min-entropy of the returned bitstrings~\cite{aaronson2023certified}.
Once the samples pass verification, a seeded randomness extractor converts them into nearly uniform random bits that can be used in downstream applications.
Such certified randomness is particularly valuable in
applications where unpredictability must be independently verifiable,
including cryptography, differential privacy, financial markets, and
blockchains~\cite{amer2025applications}.

An end-to-end certified randomness protocol has recently been
demonstrated on a 56-qubit trapped-ion quantum
processor~\cite{liu2025certified}. 
The report highlights that
classical verification is a major practical bottleneck because it
requires computing the ideal output probability of each returned
bitstring, which used four supercomputers with a combined
sustained performance of $1.1\times10^{18}$ floating-point operations
per second. This substantial computational cost on classical computers makes
verified samples a scarce resource. Therefore, making more efficient
use of these samples is central to making RCS-based randomness
certification more practical.

A substantial body of work has focused on improving the statistical properties of LXEB as an estimator of circuit fidelity. Its bias has been addressed through appropriate normalization~\cite{liu2021benchmarking}, while its precision has been improved through Fourier-based refinements~\cite{kalai2024random}. The underlying fidelity-mixture model has also been studied from a formal estimation perspective, including maximum-likelihood estimation~\cite{rinott2022statistical} and minimax-optimal recovery of the error weights~\cite{manole2025howmuch}. Given that these developments improve the accuracy of fidelity estimation from finite samples, it is reasonable to conjecture that MLE-based techniques may enable certified-randomness protocols with greater sample efficiency.

More recently, attention has begun to shift from fidelity estimation to direct discrimination between samples produced by noisy quantum devices and those generated by classical simulations.
For shallow all-to-all RCS, nonlinear cross-entropy has been shown to provide a sample-efficient means of making this distinction, and a heavy output generation (HOG)-based binary classifier was further developed to avoid estimating the mean of a benchmark score~\cite{bentsen2026sample}. For RCS-based certification, it remains unclear how different
verification statistics balance false rejection and false acceptance,
and which statistic makes the most effective use of a limited
number of verified samples. 

To address this question, we formulate the RCS-based certification as a statistical hypothesis-testing problem. This formulation allows us to evaluate verification statistics directly by the error probabilities of the certification decision, and thus to compare them on a common scale.  
To maximize the utility of a limited number of verified samples, we construct tests based on the likelihood of the fidelity mixture model, which use the full distribution of the samples and are asymptotically optimal. We compare these tests with the standard LXEB test at the same Type I error probability and across several fidelity regimes.
The comparison shows that the gap between the likelihood-based tests and the LXEB test widens as the fidelity increases.
At the perfect-fidelity endpoint, standard likelihood asymptotics break down, and we establish a nonstandard asymptotic regime in which likelihood-based testing can detect smaller discrepancies from perfect fidelity than LXEB. Across circuit simulations and experimental data from~\cite{liu2025certified}, likelihood-based tests require fewer verified samples to attain the same honest-server acceptance probability at a fixed adversary acceptance probability. This reduces the number of ideal output probabilities that must be computed for verification.

The paper is organized as follows. Section~\ref{sec:background} reviews random circuit sampling and the fidelity mixture model.
Section~\ref{sec:statistics} formulates certification as a hypothesis testing problem and introduces the tests.
Section~\ref{sec:experiments} presents experimental results on parameter estimation, hypothesis testing, and validation on real quantum data.
Section~\ref{sec:discussion} discusses implications and limitations.

\section{Background}
\label{sec:background}
This section reviews RCS from a statistical perspective. Section~\ref{sec:model-mixture} describes the two-stage sampling
process in RCS. Section~\ref{sec:mixture-model} presents the fidelity mixture model and derives the corresponding likelihood theory.
Section~\ref{sec:estimation} summarizes several estimators of the fidelity parameter.

\subsection{Random Circuit Sampling}
\label{sec:model-mixture}

RCS refers to sampling the output distribution of a random quantum
circuit~\cite{arute2019quantum,boixo2018characterizing}. Each sample is generated in two stages. First, we draw a unitary matrix
$U$ from the Haar measure, which models a sufficiently deep random circuit. Second, we perform the quantum circuit on the all-zero state and
measure its output in the computational basis to obtain a bitstring $x$.
Repeating the entire process independently $n$ times yields pairs
$(U_1,x_1),\dots,(U_n,x_n)$. We begin by formalizing this two-stage
hierarchical sampling process~\citep{Kass1989} for an ideal quantum
device.

Given the unitary matrix $U$ drawn in the first stage, the circuit
produces the state $|\psi\rangle = U|0\rangle^{\otimes q}$ before
measurement, where $|0\rangle^{\otimes q}$ denotes the all-zero state.
The Hilbert space of the $q$ qubits system has dimension $N=2^q$,
with computational basis $\{|x\rangle : x \in \{0,1\}^q\}$.
In the second stage, measuring $|\psi\rangle$ in this basis yields
the bitstring $x$ with probability
$p_{|\psi\rangle}(x) = |\langle x|\psi\rangle|^2$. We use capital letters $|\Psi\rangle$ and $X$ to represent the corresponding random objects. 

The quantum state $|\Psi\rangle$ is a Haar-random state~\cite{mele2024introduction}. Consequently, for any bitstring $x$ chosen independently of $|\Psi\rangle$, the output probability $p_{|\Psi\rangle}(x) = |\langle x | \Psi \rangle|^2$ follows a $\mathrm{Beta}(1, N-1)$ distribution, which is approximately the Porter--Thomas distribution~\cite{boixo2018characterizing} for large values of $N$. Conditional on
$|\Psi\rangle=|\psi\rangle$, a measurement outcome $X$ is sampled from
the distribution induced by the quantum state $|\psi\rangle$, i.e., $X \mid \{|\Psi\rangle = |\psi\rangle\} \sim p_{|\psi\rangle}(\cdot)$. Under the joint distribution of \((|\Psi\rangle,X)\), $p_{|\Psi\rangle}(X)$ follows a
$\mathrm{Beta}(2, N-1)$ distribution. Table~\ref{tab:sampling-notation} describes the different situations.

\begin{table}[htbp]
\centering
\small
\renewcommand{\arraystretch}{1.35}
\begin{tabularx}{\textwidth}{
    >{\raggedright\arraybackslash}p{0.25\textwidth}
    >{\raggedright\arraybackslash}X
    >{\raggedright\arraybackslash}X
}
\toprule
& \textbf{Random measurement outcome $X$}
& \textbf{Fixed measurement outcome $x$} \\
\midrule
\textbf{Random quantum state $|\Psi\rangle$}
& $p_{|\Psi\rangle}(X)$ is random in both $|\Psi\rangle$
  and $X$, and it follows $\operatorname{Beta}(2,N-1)$.
& $p_{|\Psi\rangle}(x)$ is random only in $|\Psi\rangle$,
  and it follows $\operatorname{Beta}(1,N-1)$. \\
\addlinespace
\textbf{Fixed quantum state $|\psi\rangle$}
& 
$p_{|\psi\rangle}(X)$ is random only in $X$, with
distribution
$\sum_x p_{|\psi\rangle}(x)\delta_{p_{|\psi\rangle}(x)}$.

& 
$p_{|\psi\rangle}(x)=\Prob(X=x\mid|\Psi\rangle=|\psi\rangle)$ is deterministic,
with its value given by $\abs{\braket{x}{\psi}}^2$.
  \\
\bottomrule
\end{tabularx}
\caption{Four cases of randomness in the measurement
probability. Here, $\delta_a$ denotes the Dirac probability
measure at $a$.}
\label{tab:sampling-notation}
\end{table}

For simplicity, we use the notation
\begin{equation}
\label{eq:z-def}
z = z(|\psi\rangle, x) := N p_{|\psi\rangle}(x),
\end{equation}
where $|\psi\rangle = U|0\rangle^{\otimes q}$, and let
$Z$ denote the corresponding random variable. 

This two-stage sampling process can be used to assess whether
an untrusted server actually performed the requested quantum computation~\cite{aaronson2023certified,liu2025certified}.
The client generates the circuits in the first stage and sends their descriptions
to the server. The client then asks the server to carry out the second stage by running
the circuits and returning the resulting bitstrings. Although the server returns a batch of bitstrings, the client does not know how they were generated.
For each returned bitstring $x_i$, the client can compute $z_i$ from the pair
$(U_i,x_i)$ using \eqref{eq:z-def}. The distribution of $Z_i$ depends
on how the server generates the bitstrings in the second stage.

We draw the circuits as specified in the first stage and consider two extreme cases for the second stage. Assume that $N$ is sufficiently large. If the server returns bitstrings
uniformly at random, $Z_i$ approximately follows an $\mathrm{Exp}(1)$
distribution with density $f_0(z)=e^{-z}$ for $z\geq 0$.
But if the server performs the second stage as requested, each returned
bitstring is drawn from the corresponding circuit's ideal output distribution,
and $Z_i$ approximately follows a $\mathrm{Gamma}(2,1)$ distribution
with density $f_1(z)=ze^{-z}$ for $z\geq 0$.

In practice, the distribution of \(Z_i\) can lie between these two
extreme cases.
The server may try to pass off bitstrings
generated by partial classical simulation as the results of genuine
quantum computation. Partial classical simulation can shift the distribution
of \(Z_i\) from $f_0(z)$ toward $f_1(z)$.
Even when the server honestly runs the circuits as requested, hardware noise
can shift the distribution in the opposite direction. To study these
intermediate cases, we introduce the fidelity mixture model.

\subsection{The Fidelity Mixture Model and Likelihood Theory}
\label{sec:mixture-model}
\label{sec:likelihood}

We model the combined effect of circuit noise using a global
depolarizing noise channel~\cite{arute2019quantum,liu2025certified}.
Under this model, the distribution of \(Z\) is approximately a mixture
of \(f_0(z)\) and \(f_1(z)\), with weights \(1-\varphi\) and
\(\varphi\), respectively. For large \(N\), the fidelity between the
noisy and ideal output states approaches \(\varphi\)
(see Appendix~\ref{app:noise}). We therefore refer to \(\varphi\) as
the fidelity parameter.

\begin{definition}[Fidelity mixture model~\cite{arute2019quantum,liu2025certified}]
\label{def:mixture}
For a fidelity parameter $\varphi\in[0,1]$, the fidelity mixture density is
\begin{equation}
f_{\varphi}(z)
=\varphi f_1(z)+(1-\varphi)f_0(z)
=e^{-z}\bigl((1-\varphi)+\varphi z\bigr),
\qquad z\geq0.
\label{eq:fidelity-mixture}
\end{equation}
\end{definition}
The random sample follows the fidelity mixture model,
\[
Z_1,\ldots,Z_n\iid f_{\varphi}(z).
\]
A direct computation shows
\begin{equation}
\E_{\varphi}[Z]=2\varphi+(1-\varphi)=1+\varphi,
\label{eq:mean-phi}
\end{equation}
\begin{equation}
\Var_{\varphi}(Z)=(2+4\varphi)-(1+\varphi)^2=1+2\varphi-\varphi^2.
\label{eq:variance-phi}
\end{equation}
The log-likelihood is
\[
\ell_n(\varphi)
=-\sum_{i=1}^n Z_i
+\sum_{i=1}^n\log\bigl((1-\varphi)+\varphi Z_i\bigr).
\]
The associated sample score function is
\begin{equation}
S_n(\varphi)
={\ell}_n'(\varphi)
=\sum_{i=1}^n\frac{Z_i-1}{(1-\varphi)+\varphi Z_i},
\label{eq:score-phi}
\end{equation}
and the second derivative of the log-likelihood function is
\begin{equation}
{\ell}_n''(\varphi)
=-\sum_{i=1}^n
\frac{(Z_i-1)^2}{\bigl((1-\varphi)+\varphi Z_i\bigr)^2}
\leq 0.
\label{eq:second-derivative-phi}
\end{equation} If at least one $Z_i\ne1$, ${\ell}_n$ is strictly concave on $[0,1]$, and the restricted MLE
\[
\phihat
=\arg\max_{\varphi\in[0,1]}{\ell}_n(\varphi)
\]
is almost surely unique.
(We abbreviate the MLE as $\phihat$. When it is compared with other
estimators, as in Section~\ref{sec:experiments}, it is written as
$\phiml$.)
The score equation $S_n(\varphi)=0$ has no closed-form solution, so the MLE can be computed by a one-dimensional root-finding algorithm (e.g., Newton's method, Brent's method) at negligible cost.

The Fisher information per observation is
\begin{equation}
\FI(\varphi)=\E_{\varphi}\!\left[\left(\frac{Z-1}{(1-\varphi)+\varphi Z}\right)^{2}\right].
\label{eq:fisher-information}
\end{equation}
For $\varphi=0$, it reduces to $\int_0^\infty(z-1)^2e^{-z}\,\dd z=1$. However, as $\varphi\uparrow1$, the Fisher information diverges,
indicating a boundary problem, which we analyze in detail in
Section~\ref{sec:endpoint}.
The observed information is
\begin{equation}
j_n(\varphi)
=-{\ell}_n''(\varphi)
=\sum_{i=1}^n
\frac{(Z_i-1)^2}{\bigl((1-\varphi)+\varphi Z_i\bigr)^2}.
\label{eq:observed-information}
\end{equation}
Under standard regularity conditions~\cite{Ferguson1996LargeSample}, for every fixed $\varphi\in(0,1)$,
\begin{equation}
\sqrt{n}\bigl(\phihat-\varphi\bigr)
\overset{d}{\longrightarrow}
\Normal\!\left(0,\;\frac{1}{\FI(\varphi)}\right).
\label{eq:asymptotic-normality}
\end{equation}
An estimated standard error can be obtained either by the plug-in Fisher information,
\[
\widehat{\mathrm{se}}(\phihat)=\frac{1}{\sqrt{n\,\FI(\phihat)}},
\]
or by the observed information,
\[
\widehat{\mathrm{se}}(\phihat)=\frac{1}{\sqrt{j_n(\phihat)}}.
\]

\subsection{Fidelity Estimation}
\label{sec:estimation}

We briefly review the LXEB estimator~\cite{rinott2022statistical,arute2019quantum,liu2025certified},
the logarithmic estimator~\cite{boixo2018characterizing,arute2019quantum}, and the maximum likelihood
estimator~\cite{rinott2022statistical} of the fidelity parameter $\varphi$. Table~\ref{tab:estimators} summarizes the definitions, means, and
variances of these estimators. In practice, these estimators can be truncated to the parameter space $[0,1]$.
\begin{table}[h]
\centering
\renewcommand{\arraystretch}{1.4}
\begin{tabular}{llll}
\hline
Estimator & Definition & Mean & $n\cdot$Variance \\
\hline
LXEB & $\philxeb=\frac1n\sum_{i=1}^n Z_i-1$ & $\varphi$ & $1+2\varphi-\varphi^2$ \\
Logarithmic & $\philog=\frac1n\sum_{i=1}^n\log Z_i+\gamma$ & $\varphi$ & $\pi^2/6-\varphi^2$ \\
MLE & $\phiml=\arg\max\ell_n(\varphi)$ & $\varphi$ & $1/\FI(\varphi)$ 

\\

\hline
\end{tabular}
\caption{Fidelity estimators. Here $\gamma\approx0.5772$ is the
Euler--Mascheroni constant. Mean and variance are exact for LXEB and Logarithmic. For the MLE,
they are asymptotic for fixed $\varphi\in(0,1)$.}
\label{tab:estimators}
\end{table}

The LXEB estimator inverts $\E_\varphi[Z]=1+\varphi$ from \eqref{eq:mean-phi}.
The logarithmic estimator was introduced by Boixo et al.~\cite{boixo2018characterizing}. We rederive it from the Neyman--Pearson
test of $\varphi=0$ against $\varphi=1$~\cite{neyman1933problem},
which is based on $\sum_{i=1}^n\log Z_i$ (Section~\ref{sec:log-test}).
Since $f_0$ and $f_1$ are the $\mathrm{Gamma}(1,1)$ and $\mathrm{Gamma}(2,1)$
densities, standard log-gamma moments give
\[
\E_{f_0}[\log Z]=-\gamma,\quad \Var_{f_0}(\log Z)=\frac{\pi^2}{6},\qquad
\E_{f_1}[\log Z]=1-\gamma,\quad \Var_{f_1}(\log Z)=\frac{\pi^2}{6}-1.
\]
Hence $\E_\varphi[\log Z]=\varphi-\gamma$ is affine in $\varphi$, which
yields the unbiased estimator $\philog$.
Its variance in Table~\ref{tab:estimators} follows from the law of total
variance, conditioning on which mixture component $Z$ is drawn from,
\[
\Var_\varphi(\log Z)
=\varphi\Bigl(\frac{\pi^2}{6}-1\Bigr)+(1-\varphi)\frac{\pi^2}{6}+\varphi(1-\varphi)
=\frac{\pi^2}{6}-\varphi^2 .
\]

For every fixed $\varphi\in(0,1)$, the MLE is asymptotically optimal among all regular estimators in the sense of Le Cam~\cite{lecam2000asymptotics}. This is why MLE-based tests offer better sample efficiency. 
The asymptotic relative efficiencies (ARE) of the estimators are
\begin{equation}
   \mathrm{ARE}(\philxeb,\phiml)=\frac{1}{(1+2\varphi-\varphi^2)\,\FI(\varphi)},
   \qquad
   \mathrm{ARE}(\philog,\phiml)=\frac{1}{(\pi^2/6-\varphi^2)\,\FI(\varphi)}.
\label{eq:are}
\end{equation}
Both are strictly less than one on $(0,1)$.

In the certified randomness protocol, the estimated fidelity is compared with a prescribed threshold. An estimate above this threshold can provide evidence of genuine quantum computation, since classical simulation is believed to be unable to achieve such a fidelity within the time limit. In the next section, we further formulate this decision process as a statistical hypothesis testing problem.
\section{Statistical Hypothesis Testing Framework}
\label{sec:statistics}
This section casts certification as a one-sided composite hypothesis test and constructs the procedures used in the rest of the paper.
Section~\ref{sec:stat-formulation} formalizes the testing problem.
Section~\ref{sec:testing-procedures} introduces the LXEB, logarithmic, Wald, score, and generalized likelihood ratio tests (GLRT). Section~\ref{sec:endpoint} analyzes tests against an ideal quantum device, $\varphi=1$, where the regularity conditions fail.

\subsection{The Testing Problem}
\label{sec:stat-formulation}

Within the protocol's time limit, current classical simulation methods are expected to achieve substantially lower fidelity than a noisy quantum device~\cite{liu2025certified}.
Following the adversary model of~\cite[Fig.~2a]{liu2025certified}, an adversarial server may therefore combine the two sources: for each challenge circuit, it either samples a bitstring from a quantum computer or generates one by classical simulation, mixing a limited number of genuine quantum samples with classically simulated ones to raise the fidelity estimated from the returned samples while returning as few quantum samples as possible. Since $f_\varphi$ is affine in $\varphi$, if a fraction $q$ of the returned samples, in random order, come from a quantum computer with fidelity $\varphi_q$ and the rest from a classical simulation with fidelity $\varphi_c<\varphi_q$, each $Z_i$ marginally follows $f_{\varphi_{\mathrm{adv}}}$ with $\varphi_{\mathrm{adv}}=q\varphi_q+(1-q)\varphi_c$.
For a reference fidelity $\varphi_0\in(0,1)$, if $\varphi\leq\varphi_0$, the returned bitstrings may have been partially generated by a classical computer. Such bitstrings are pseudorandom and could be controlled by the server, so we call this the adversarial case, and the case $\varphi>\varphi_0$ the honest case. Deciding between the two from the returned bitstrings is naturally a hypothesis testing problem. Accepting the bitstrings in the adversarial case is more harmful than rejecting them in the honest case, so we take the adversarial case as the null hypothesis. Using $Z_1,\dots,Z_n$ computed from the returned samples, we test
\begin{equation}
H_0:\varphi\leq\varphi_0
\qquad\text{versus}\qquad
H_1:\varphi>\varphi_0.
\label{eq:unified-hypothesis}
\end{equation}

Rejecting $H_0$ provides evidence that the returned samples came from an honest server. A Type~I error occurs when an adversary is accepted, and a Type~II error occurs when an honest server is rejected. In the setting of~\cite{liu2025certified}, the significance level $\alpha$ of the test in \eqref{eq:unified-hypothesis} is given by $\varepsilon_{\mathrm{adv}}$, the upper bound on the probability of accepting an adversary, and the Type~II error probability is the honest-server failure probability $p_{\mathrm{fail}}$.

Let $\varphi_1\in(0,1)$ denote the fidelity that a noisy quantum device is able to achieve. The reference fidelity $\varphi_0$ must be strictly smaller than $\varphi_1$, since at $\varphi_0=\varphi_1$ the power of any test of size $\alpha$ is at most $\alpha$. We choose $\varphi_0$ by the two-point specification used in sequential testing~\cite{wald1945sequential} and in sample size determination~\cite{lachin1981introduction}: at a reference sample size $n_0$, the test should have Type~I error probability $\alpha$ at $\varphi_0$ and Type~II error probability $\beta$ at $\varphi_1$. By \eqref{eq:asymptotic-normality}, the test that rejects $H_0$ when $\phiml>\varphi_0+z_{1-\alpha}/\sqrt{n_0\FI(\varphi_0)}$ has size approximately $\alpha$, where $z_{1-\alpha}=\Phi^{-1}(1-\alpha)$ and $\Phi$ is the standard normal distribution function. Since $\phiml$ is approximately $\Normal\{\varphi_1,1/(n_0\FI(\varphi_1))\}$ under $\varphi_1$, setting its power at $\varphi_1$ to $1-\beta$ gives
\begin{equation}
\varphi_1-\varphi_0=\frac{z_{1-\alpha}}{\sqrt{n_0\FI(\varphi_0)}}+\frac{z_{1-\beta}}{\sqrt{n_0\FI(\varphi_1)}},
\label{eq:phi0-choice}
\end{equation}
which we solve numerically for $\varphi_0$.
The gap $\varphi_1-\varphi_0$ is the minimum detectable effect~\cite{bloom1995minimum} of this test. The gap widens as $\alpha$ decreases so that the test maintains power $1-\beta$ at $\varphi_1$ (provided \eqref{eq:phi0-choice} admits a solution $\varphi_0\in(0,\varphi_1)$). In the setting of~\cite{liu2025certified}, the protocol requires $\varepsilon_{\mathrm{adv}}$ to be small, ranging from $10^{-2}$ down to $10^{-6}$, so $\varphi_0$ must be chosen sufficiently below $\varphi_1$ by at least the minimum detectable effect to maintain nontrivial power at $\varphi_1$.

A uniformly most powerful (UMP) level-$\alpha$ test would be the optimal choice, since it maximizes power against every $\varphi>\varphi_0$ simultaneously. However, no UMP test exists for $n\ge2$ (Appendix~\ref{app:noump}). The proof uses the following monotonicity property. Consider a test that rejects $H_0$ when $T(Z_1,\dots,Z_n)$ exceeds a critical value, where $T$ is nondecreasing in each $Z_i$. Since $\Prob_\varphi(Z>z)=e^{-z}(1+\varphi z)$ is increasing in $\varphi$, each $Z_i$ becomes stochastically larger as $\varphi$ increases, and increasing any $Z_i$ never turns a rejection into an acceptance. Hence the rejection probability is nondecreasing in $\varphi$, and the size of the test equals its rejection probability at the boundary point $\varphi_0$,
\[
\sup_{\varphi\le\varphi_0}\Prob_\varphi(\text{reject }H_0)
=\Prob_{\varphi_0}(\text{reject }H_0).
\]
The absence of a UMP test motivates comparing several tests, which are introduced in Section~\ref{sec:testing-procedures}. For any of them whose statistic is nondecreasing in each $Z_i$, the critical value can therefore be determined from the distribution of the statistic at $\varphi=\varphi_0$ alone.

\subsection{Hypothesis Testing Procedures}
\label{sec:testing-procedures}

We now construct tests of \eqref{eq:unified-hypothesis} from five test statistics: $\Txeb$, $\Tlog$, $\Tscore$, $\Twald$, and $\Tglrt$.  Large values of each statistic provide evidence against $H_0$, and the corresponding test rejects $H_0$ when the statistic exceeds a critical value.

The statistics $\Txeb$, $\Tlog$, $\Tscore$, and $\Tglrt$ are nondecreasing in each $Z_i$. By the monotonicity property in Section~\ref{sec:stat-formulation}, a critical value $c$ chosen so that $\Prob_{\varphi_0}(T>c)=\alpha$ yields a test of size $\alpha$ for all of the composite null. The Wald statistic $\Twald$ is standardized by an estimated standard error, which need not preserve this monotonicity, so we justify the Wald test asymptotically (Section~\ref{sec:wald-test}).

Only $\Txeb$ has a null distribution available in closed form (Section~\ref{sec:lxeb-test}). For the other statistics, the critical value can be taken from the asymptotic null distribution or estimated by Monte Carlo simulation under $\varphi=\varphi_0$~\cite{barnard1963discussion}. The Monte Carlo approach is practical here because $f_{\varphi_0}$ contains no unknown parameter and sampling from it requires no circuit simulation, so its cost is negligible compared with computing the ideal output probabilities. 

\subsubsection{The LXEB test}
\label{sec:lxeb-test}

The LXEB test~\cite{liu2025certified} is based on the sample mean of $Z_1,\ldots,Z_n$,
\begin{equation}
\Txeb=\overline{Z}_n=\frac{1}{n}\sum_{i=1}^n Z_i .
\label{eq:sxeb}
\end{equation}
Since $\E_\varphi[\Txeb]=1+\varphi$ by \eqref{eq:mean-phi}, large values of $\Txeb$ provide evidence against $H_0$. The statistic and the LXEB estimator in Table~\ref{tab:estimators} differ by a constant.

The distribution of $\Txeb$ is available in closed form~\cite{liu2025certified}. Let $K$ be the number of samples drawn from the $\operatorname{Gamma}(2,1)$ distribution, so that $K\sim\operatorname{Binomial}(n,\varphi)$. Conditional on $K=k$, the sum $n\Txeb$ adds $k$ independent $\operatorname{Gamma}(2,1)$ variables and $n-k$ independent $\operatorname{Gamma}(1,1)$ variables, so
\begin{equation}
n\Txeb\mid\{K=k\}\sim\operatorname{Gamma}(n+k,1).
\label{eq:conditional-gamma}
\end{equation}
Averaging over $K$ gives the cumulative distribution function
\begin{equation}
F_{n,\varphi}(t)
=\Prob_\varphi(\Txeb\le t)
=\sum_{k=0}^n\binom{n}{k}\varphi^k(1-\varphi)^{n-k}F_{\operatorname{Gamma}(n+k,1)}(nt),
\label{eq:exact-lxeb-cdf}
\end{equation}
where $F_{\operatorname{Gamma}(r,1)}$ denotes the cumulative distribution function of the Gamma distribution with shape $r$ and rate $1$.

Since $\Txeb$ is increasing in each $Z_i$, the size of the test is attained at $\varphi=\varphi_0$ for every $n$. The critical value
\begin{equation}
c_{n,\alpha}^{\mathrm{LXEB}}(\varphi_0)=F_{n,\varphi_0}^{-1}(1-\alpha)
\label{eq:exact-lxeb-pvalue}
\end{equation}
is well defined because $F_{n,\varphi_0}$ is continuous and strictly increasing on $(0,\infty)$. The LXEB test rejects $H_0$ when
\begin{equation}
\Txeb>c_{n,\alpha}^{\mathrm{LXEB}}(\varphi_0),
\label{eq:exact-lxeb-rejection}
\end{equation}
and has size exactly $\alpha$ for every sample size $n$.

The LXEB test uses the data only through their sample mean, whereas the tests below are constructed from the densities $f_0$, $f_1$, and $f_\varphi$ themselves.

\subsubsection{The logarithmic test}
\label{sec:log-test}

The logarithmic statistic~\cite{boixo2018characterizing} we rederived is motivated by the Neyman--Pearson
lemma~\cite{neyman1933problem,lehmann2005testing}.
For the two simple hypotheses $H_0:\varphi=0$ versus
$H_1:\varphi=1$, the log-likelihood ratio for a single
observation is
\[
\log\frac{f_1(z)}{f_0(z)}=\log z.
\]
Thus, by the Neyman--Pearson lemma, the most powerful
level-$\alpha$ test rejects $H_0$ for large values of
$\sum_{i=1}^n\log Z_i$. We use the average
\begin{equation}
\Tlog=\frac{1}{n}\sum_{i=1}^n\log Z_i
\label{eq:slog}
\end{equation}
as a test statistic for \eqref{eq:unified-hypothesis}. From Section~\ref{sec:estimation}, $\Tlog=\philog-\gamma$, with $\E_\varphi[\Tlog]=\varphi-\gamma$, so large values of $\Tlog$ provide evidence against $H_0$.

Since $\Tlog$ is increasing in each $Z_i$, the size of the test is again attained at $\varphi=\varphi_0$. The null distribution of $\Tlog$ at $\varphi_0$ is not available in a convenient closed form, but the central limit theorem gives
\begin{equation}
\sqrt{n}\,\frac{\Tlog-(\varphi_0-\gamma)}{\sqrt{\pi^2/6-\varphi_0^2}}
\overset{d}{\longrightarrow}\Normal(0,1)
\qquad\text{under }\varphi=\varphi_0 .
\label{eq:log-standardized}
\end{equation}
The test that rejects $H_0$ when
\begin{equation}
\Tlog>\varphi_0-\gamma+z_{1-\alpha}\sqrt{\frac{\pi^2/6-\varphi_0^2}{n}}
\label{eq:log-rejection}
\end{equation}
therefore has asymptotic level $\alpha$. The critical value in \eqref{eq:log-rejection} can also be replaced by a Monte Carlo estimate of the $(1-\alpha)$-quantile of $\Tlog$ under $\varphi=\varphi_0$.

\subsubsection{The Rao score test}
\label{sec:score}

The score test~\cite{rao1948large} evaluates the score function \eqref{eq:score-phi} at the reference fidelity,
\[
S_n(\varphi_0)=\sum_{i=1}^n s_i(\varphi_0),
\qquad
s_i(\varphi_0)=\frac{Z_i-1}{(1-\varphi_0)+\varphi_0 Z_i},
\]
and therefore requires neither the MLE nor numerical optimization. For $\varphi_0\in[0,1)$, the summands $s_i(\varphi_0)$ are i.i.d.\ under $\varphi=\varphi_0$ with mean zero and variance $\FI(\varphi_0)\in(0,\infty)$, where $\FI$ is the Fisher information \eqref{eq:fisher-information}. By the central limit theorem, the score statistic
\begin{equation}
\Tscore=\frac{S_n(\varphi_0)}{\sqrt{n\,\FI(\varphi_0)}}
\label{eq:score-statistic}
\end{equation}
satisfies $\Tscore\overset{d}{\to}\Normal(0,1)$ under $\varphi=\varphi_0$, and its standardization involves no estimated quantity. Replacing $n\FI(\varphi_0)$ by the observed information $j_n(\varphi_0)$ in \eqref{eq:observed-information} gives an asymptotically equivalent statistic. We use the expected information because it keeps $\Tscore$ nondecreasing in each $Z_i$, so its size over $H_0$ is attained at $\varphi=\varphi_0$. The score test of asymptotic level $\alpha$ therefore rejects $H_0$ when
\begin{equation}
\Tscore>z_{1-\alpha}.
\label{eq:score-rejection}
\end{equation}

\subsubsection{The Wald test}
\label{sec:wald-test}

The Wald statistic~\cite{wald1943tests} standardizes the difference between the MLE and the reference fidelity,
\begin{equation}
\Twald
=\frac{\phihat-\varphi_0}{\widehat{\operatorname{se}}(\phihat)},
\qquad
\widehat{\operatorname{se}}(\phihat)
=\frac{1}{\sqrt{j_n(\phihat)}}.
\label{eq:regular-wald}
\end{equation}
Under $\varphi=\varphi_0$, the asymptotic normality~\eqref{eq:asymptotic-normality} of the MLE, together with $n^{-1}j_n(\phihat)\overset{p}{\to}\FI(\varphi_0)$, gives $\Twald\overset{d}{\to}\Normal(0,1)$, so the Wald test of asymptotic level $\alpha$ rejects $H_0$ when
\begin{equation}
\Twald>z_{1-\alpha}.
\label{eq:regular-wald-rejection}
\end{equation}
For fixed $\varphi<\varphi_0$, consistency of $\phihat$ implies $\Twald\overset{p}{\to}-\infty$, so $\Prob_\varphi(\Twald>z_{1-\alpha})\to0$. Hence
\[
\lim_{n\to\infty}\Prob_\varphi(\Twald>z_{1-\alpha})\le\alpha
\qquad\text{for every }\varphi\le\varphi_0,
\]
that is, the Wald test is pointwise asymptotically of level $\alpha$~\cite[Chapter~11]{lehmann2005testing}.
Equivalently, \eqref{eq:regular-wald-rejection} rejects $H_0$ if and only if the lower endpoint of the one-sided asymptotic $(1-\alpha)$ Wald confidence interval $[\phihat-z_{1-\alpha}\widehat{\operatorname{se}}(\phihat),\,1]$ exceeds $\varphi_0$,
\begin{equation}
\phihat-z_{1-\alpha}\,\widehat{\operatorname{se}}(\phihat)>\varphi_0,
\label{eq:wald-lower-bound}
\end{equation}
meaning that the confidence interval is disjoint from the null region $[0,\varphi_0]$.

The Wald test relies on the asymptotic normality of the MLE.
This approximation is not uniform in $\varphi_0$, and the test can be unreliable when $\varphi_0$ is close to one or when $n$ is small and $\phihat$ is likely to hit the boundary. Choosing the rejection threshold by Monte Carlo simulation under $\varphi=\varphi_0$ removes the reliance on the normal approximation.

\subsubsection{The one-sided generalized likelihood ratio test}
\label{sec:glrt}

The generalized likelihood ratio compares the maximum of the likelihood over $[0,1]$ with its maximum over the null region $[0,\varphi_0]$.
By the concavity \eqref{eq:second-derivative-phi} of the log-likelihood, the MLE under $H_0$ is $\phihat_0=\min\{\phihat,\varphi_0\}$, so the GLRT statistic is
\begin{equation}
\Tglrt
=2\bigl\{\ell_n(\phihat)-\ell_n(\phihat_0)\bigr\}
=2\bigl\{\ell_n(\phihat)-\ell_n(\varphi_0)\bigr\}
\mathbf{1}\bigl\{\phihat>\varphi_0\bigr\},
\label{eq:glrt-statistic}
\end{equation}
and large values provide evidence against $H_0$.

To derive the null critical value, suppose $\varphi=\varphi_0$. With probability tending to one, $\phihat$ is interior and $S_n(\phihat)=0$. On this event, a second-order Taylor expansion of $\ell_n$ about $\phihat$ gives
\[
2\bigl\{\ell_n(\phihat)-\ell_n(\varphi_0)\bigr\}
=j_n(\widetilde\varphi_n)(\phihat-\varphi_0)^2,
\]
where $j_n$ is the observed information \eqref{eq:observed-information} and $\widetilde\varphi_n$ lies between $\phihat$ and $\varphi_0$. Consistency of $\phihat$ and a uniform law of large numbers imply that $n^{-1}j_n(\widetilde\varphi_n)\overset{p}{\to}\FI(\varphi_0)$. Let $V_n=\sqrt{n\FI(\varphi_0)}\,(\phihat-\varphi_0)$, so that $V_n\overset{d}{\to}\Normal(0,1)$ by \eqref{eq:asymptotic-normality}, and write $x_+=\max\{x,0\}$. Then
\[
\Tglrt=\bigl\{(V_n)_+\bigr\}^2+o_p(1),
\]
and hence
\begin{equation}
\Tglrt\overset{d}{\longrightarrow}\bigl(V_+\bigr)^2\overset{d}{=}\tfrac12\delta_0+\tfrac12\chi_1^2,
\qquad V\sim \Normal(0,1),
\label{eq:regular-glrt-limit}
\end{equation}
where $\delta_0$ denotes the point mass at zero, the atom corresponds to the event $\{\phihat\le\varphi_0\}$.
For $0<\alpha<1/2$, the $(1-\alpha)$-quantile of the limit distribution is $z_{1-\alpha}^2$, since
\[
\Prob\bigl\{(V_+)^2>z_{1-\alpha}^2\bigr\}
=\Prob(V>z_{1-\alpha})=\alpha.
\]
The one-sided GLRT therefore rejects $H_0$ when
\begin{equation}
\Tglrt>z_{1-\alpha}^2.
\label{eq:regular-glrt-rejection}
\end{equation}
By the concavity of $\ell_n$, $\Tglrt=2\sup_{\varphi_0\le\varphi\le1}\{\ell_n(\varphi)-\ell_n(\varphi_0)\}$. For each $\varphi\ge\varphi_0$, the log-likelihood ratio $\ell_n(\varphi)-\ell_n(\varphi_0)=\sum_{i=1}^n\log\{f_\varphi(Z_i)/f_{\varphi_0}(Z_i)\}$ is nondecreasing in each $Z_i$ (Appendix~\ref{app:noump}), and hence so is $\Tglrt$. The size of the test therefore equals $\Prob_{\varphi_0}(\Tglrt>z_{1-\alpha}^2)$, which converges to $\alpha$ by \eqref{eq:regular-glrt-limit}.

\subsection{Local power and sample efficiency}
\label{sec:local-efficiency}

Fix $\varphi_0\in(0,1)$ and $\alpha\in(0,1/2)$, and consider the local alternatives
\begin{equation}
\varphi_n
=
\varphi_0+\frac{h}{\sqrt{n\FI(\varphi_0)}},
\qquad h>0.
\label{eq:regular-local-alternative}
\end{equation}
Under $\varphi=\varphi_n$, local asymptotic normality~\cite[Chapter~7]{vaart1998asymptotic} and Le~Cam's third lemma~\cite[Chapter~6]{vaart1998asymptotic} yield $\Tscore\overset{d}{\to}\Normal(h,1)$, $\Twald\overset{d}{\to}\Normal(h,1)$, and $\Tglrt\overset{d}{\to}\{(h+V)_+\}^2$ with $V\sim \Normal(0,1)$. The score, Wald, and generalized likelihood ratio tests therefore share the limiting local power
\begin{equation}
\pi^*(h)
=
1-\Phi\bigl(z_{1-\alpha}-h\bigr).
\label{eq:regular-glrt-power}
\end{equation}

By~\cite[Theorem~15.4]{vaart1998asymptotic}, for every sequence of tests that is asymptotically of level $\alpha$ for \eqref{eq:unified-hypothesis}, the limit superior of its power under \eqref{eq:regular-local-alternative} is at most $\pi^*(h)$.
Although no UMP test exists (Section~\ref{sec:stat-formulation}), the three likelihood-based tests are therefore asymptotically uniformly most powerful against the local alternatives \eqref{eq:regular-local-alternative}~\cite[Chapter~15]{vaart1998asymptotic}. The LXEB and logarithmic tests do not attain this bound. Under \eqref{eq:regular-local-alternative}, Le~Cam's third lemma gives
\[
\sqrt n\,\frac{\Txeb-(1+\varphi_0)}{\sqrt{1+2\varphi_0-\varphi_0^2}}\overset{d}{\longrightarrow}\Normal\bigl(h\sqrt{e_{\mathrm{LXEB}}},1\bigr),
\qquad
\sqrt n\,\frac{\Tlog-(\varphi_0-\gamma)}{\sqrt{\pi^2/6-\varphi_0^2}}\overset{d}{\longrightarrow}\Normal\bigl(h\sqrt{e_{\mathrm{Log}}},1\bigr),
\] where
\begin{align*}
e_{\mathrm{LXEB}}&=\mathrm{ARE}(\philxeb,\phiml)=\{(1+2\varphi_0-\varphi_0^2)\,\FI(\varphi_0)\}^{-1},\\
e_{\mathrm{Log}}&=\mathrm{ARE}(\philog,\phiml)=\{(\pi^2/6-\varphi_0^2)\,\FI(\varphi_0)\}^{-1}
\end{align*}
are the asymptotic relative efficiencies of the estimators in \eqref{eq:are} evaluated at $\varphi=\varphi_0$ (suppressing the dependence on $\varphi_0$). Setting $e_T=1$ for the likelihood-based tests, the limiting local power of each test $T$ is
\begin{equation}
\pi_T(h)=1-\Phi\bigl(z_{1-\alpha}-h\sqrt{e_T}\bigr).
\label{eq:local-power}
\end{equation}
Since both $e_{\mathrm{LXEB}}$ and $e_{\mathrm{Log}}$ are strictly less than one for every $\varphi_0\in(0,1)$, both tests have strictly smaller limiting local power than the likelihood-based tests for all $h>0$.

By \eqref{eq:local-power}, for any target power $1-\beta\in(\alpha,1)$, test $T$ attains limiting power at least $1-\beta$ at level $\alpha$ when $h\sqrt{e_T}\geq z_{1-\alpha}+z_{1-\beta}$. Substituting $h=\sqrt{n\FI(\varphi_0)}(\varphi-\varphi_0)$ for a nearby alternative $\varphi>\varphi_0$ gives the approximate minimum sample size
\begin{equation}
n\;\approx\;e_T^{-1}\,
\frac{\bigl(z_{1-\alpha}+z_{1-\beta}\bigr)^2}
{\FI(\varphi_0)\,\bigl(\varphi-\varphi_0\bigr)^2}.
\label{eq:sample-size}
\end{equation}
Thus $e_T\in(0,1]$ coincides with the Pitman asymptotic relative efficiency (Pitman ARE) of $T$ with respect to the likelihood-based tests~\cite[Chapter~14]{vaart1998asymptotic}, defined as the limiting ratio of sample sizes needed to achieve the same power $1-\beta$ at level $\alpha$ as $\varphi\downarrow\varphi_0$. Specifically, for $T\in\{\mathrm{LXEB},\mathrm{Log}\}$ with underlying estimator $\hat{\varphi}_T$ of per-sample asymptotic variance $v_T(\varphi_0)$,
\[
e_T
= \lim_{\varphi\downarrow\varphi_0}\frac{n_{\mathrm{lik}}(\alpha,\beta,\varphi)}{n_T(\alpha,\beta,\varphi)}
= \frac{\FI(\varphi_0)^{-1}}{v_T(\varphi_0)}
= \mathrm{ARE}(\hat{\varphi}_T,\phiml)\big|_{\varphi=\varphi_0}.
\]
Equivalently, $e_T^{-1}$ is the limiting factor by which $T$ requires more samples than a likelihood-based test. Likewise, the Pitman ARE of the logarithmic test with respect to the LXEB test is
\[
\mathrm{ARE}(\Tlog,\Txeb)
=\frac{e_{\mathrm{Log}}}{e_{\mathrm{LXEB}}}
=\frac{1+2\varphi_0-\varphi_0^2}{\pi^2/6-\varphi_0^2},
\]
which exceeds one if and only if $\varphi_0>(\pi^2/6-1)/2\approx0.322$~\cite{arute2019quantum}. These ratios hold for fixed $\alpha$ and $\beta$, and they do not describe how the sample sizes compare as $\alpha\to0$.

\subsection{The perfect-fidelity endpoint}
\label{sec:endpoint}

As quantum hardware improves toward fault tolerance, a natural question is how close to unity a device's fidelity can be certified when the data are generated by an ideal circuit ($\varphi=1$). The local asymptotic normality theory of Section~\ref{sec:local-efficiency} does not answer this question, because two regularity conditions fail at $\varphi=1$: the parameter lies on the boundary of the parameter space, and the Fisher information is infinite.

To see the second failure, let
\begin{equation}
Y_i=\frac{1}{Z_i}-1,
\label{eq:endpoint-score-variable}
\end{equation}
so that $(1-\varphi)+\varphi Z_i=Z_i\{1+(1-\varphi)Y_i\}$ and
\begin{equation}
\ell_n(\varphi)-\ell_n(1)
=\sum_{i=1}^n\log\{1+(1-\varphi)Y_i\}.
\label{eq:endpoint-loglikelihood-ratio}
\end{equation}
Under $\varphi=1$, where $Z_i\sim\operatorname{Gamma}(2,1)$,
\begin{equation}
\E_1[Y_i]=0,
\qquad
\FI(1)=\E_1[Y_i^2]=\int_0^\infty\frac{(z-1)^2}{z}e^{-z}\,\dd z=\infty.
\label{eq:infinite-information}
\end{equation}
Hence neither the classical theory for interior parameter values nor the boundary theory of~\cite{self1987asymptotic}, which assumes finite Fisher information, applies, and the local scale need not be $n^{-1/2}$.

The divergence is logarithmic. The truncated second moment satisfies

\begin{equation}
L(x)=\E_1\!\left[Y^2\mathbf{1}\{|Y|\leq x\}\right]\sim\log x
\label{eq:truncated-variance-asymptotic}
\end{equation}
(Appendix~\ref{app:endpoint}), so $Y$ lies in the domain of attraction of the normal law, with normalizing constants $a_n$ defined by $a_n^2=nL(a_n)$, which satisfy
\begin{equation}
a_n\sim\sqrt{\frac{n\log n}{2}}.
\label{eq:an-asymptotic}
\end{equation}

\begin{theorem}[Endpoint asymptotics]
\label{thm:endpoint}
Let $\Delta_n=a_n^{-1}\sum_{i=1}^nY_i$, fix $\alpha\in(0,1/2)$, and for $h>0$ let $\varphi_{0,n}=1-h/a_n$.
\begin{enumerate}[label=(\roman*)]
\item Under $\varphi=1$, uniformly in $g$ over compact subsets of $[0,\infty)$,
\begin{equation}
\ell_n(1-g/a_n)-\ell_n(1)=g\Delta_n-\frac{g^2}{2}+o_p(1),
\qquad
\Delta_n\overset{d}{\longrightarrow}\Normal(0,1).
\label{eq:nonregular-lan}
\end{equation}
\item Consider the GLRT of \eqref{eq:unified-hypothesis} with $\varphi_0=\varphi_{0,n}$ that rejects $H_0$ when $\Tglrt$ exceeds its $(1-\alpha)$-quantile under $\varphi=\varphi_{0,n}$. This critical value converges to
\begin{equation}
c_\alpha(h)=
\begin{cases}
z_{1-\alpha}^2, & h\geq z_{1-\alpha},\\
2hz_{1-\alpha}-h^2, & 0<h<z_{1-\alpha},
\end{cases}
\label{eq:endpoint-glrt-limit}
\end{equation}
and the power of the test at $\varphi=1$ converges to
\begin{equation}
\pi_{\mathrm{GLRT}}(h)=1-\Phi(z_{1-\alpha}-h).
\label{eq:endpoint-glrt-power}
\end{equation}
\item For the LXEB test of \eqref{eq:unified-hypothesis} with $\varphi_0=\varphi_{0,n}$, the power at $\varphi=1$ converges to $\alpha$. If instead $\varphi_{0,n}=1-h/\sqrt n$, the power of the LXEB test at $\varphi=1$ converges to
\begin{equation}
\pi_{\mathrm{LXEB}}(h)=1-\Phi\bigl(z_{1-\alpha}-h/\sqrt2\bigr),
\label{eq:endpoint-lxeb-power}
\end{equation}
while the power of the GLRT, calibrated at $\varphi=\varphi_{0,n}$ as in~(ii), converges to one.
\end{enumerate}
\end{theorem}

The proof is given in Appendix~\ref{app:endpoint}.
Part~(ii) has the same form as the regular result \eqref{eq:regular-glrt-power}, with the local scale $\{n\FI(\varphi_0)\}^{-1/2}$ replaced by $a_n^{-1}\asymp(n\log n)^{-1/2}$. Thus the GLRT has nontrivial power against an ideal device when $1-\varphi_0$ is of order $(n\log n)^{-1/2}$.
The critical value \eqref{eq:endpoint-glrt-limit} equals the regular value $z_{1-\alpha}^2$ of \eqref{eq:regular-glrt-rejection} only for $h\geq z_{1-\alpha}$. For smaller $h$, the boundary $\varphi=1$ truncates the alternative, and the regular critical value gives a conservative test; calibration by Monte Carlo simulation under $\varphi=\varphi_{0,n}$ avoids this case distinction.
By part~(iii), the LXEB test, whose statistic has finite variance at $\varphi=1$, needs $1-\varphi_0$ of order $n^{-1/2}$ for nontrivial power. Near the endpoint the two tests therefore differ in rate, whereas for fixed $\varphi_0\in(0,1)$ their required sample sizes differ only by the constant factor $e_{\mathrm{LXEB}}^{-1}$ in \eqref{eq:sample-size}.

\section{Experiments}
\label{sec:experiments}

We now empirically demonstrate how likelihood-based hypothesis tests reduce the computational budget required for classical verification. Specifically, we show that the likelihood-based methods achieve the smallest mean squared error and reach each target power with the fewest samples, both in simulation and on experimental data from current quantum hardware. We compare the estimators (Section~\ref{sec:estimation-results}) and tests (Section~\ref{sec:testing}) on simulated data, and repeat both comparisons on experimental data from a real quantum computer~\cite{liu2025certified} (Section~\ref{sec:real-data}).

In the two-stage sampling scheme of Section~\ref{sec:model-mixture}, every
sample pair comes from a newly drawn random circuit.
However, simulating a new circuit for every sample is computationally infeasible at the scale of our experiments.
The simulations in Sections~\ref{sec:estimation-results} and~\ref{sec:testing} therefore draw all samples from a single random circuit.
We verified that the output probabilities of this circuit approximately follow the Porter--Thomas distribution and its size-biased version~\cite{liu2025certified}, so the theory developed in Sections~\ref{sec:background} and~\ref{sec:statistics} applies (Appendix~\ref{app:pt-validation}).

The circuit has the same structure as the challenge
circuits of~\cite{liu2025certified}, with depth $d = 10$ and $q = 20$ qubits.
It consists of $d$ layers of two-qubit gates, alternating with $d + 1$ layers
of random single-qubit gates on all qubits.
Appendix~\ref{app:circuit-structure} describes the construction in detail.
The circuit's ideal output distribution $p_{\mathrm{ideal}}$ is computed
exactly with the statevector simulator of Qiskit~\cite{qiskit2024}.
Noise is modeled by a global depolarizing channel (Appendix~\ref{app:noise}).
Unless stated otherwise, the sample size is $n = 1500$, close to the $1522$
samples of the real quantum device experimental dataset used in Section~\ref{sec:real-data}, and each experiment uses $10^5$ Monte Carlo replications. The estimators and the Wald statistic are computed without truncation to $[0,1]$. The code and data needed to reproduce all results are available on \href{https://github.com/DongDongShiShi/STAT-for-certified-randomness}{GitHub}.

\subsection{Fidelity Estimation}
\label{sec:estimation-results}

\begin{figure}[htbp!]
\centering
\includegraphics[width=0.7\linewidth]{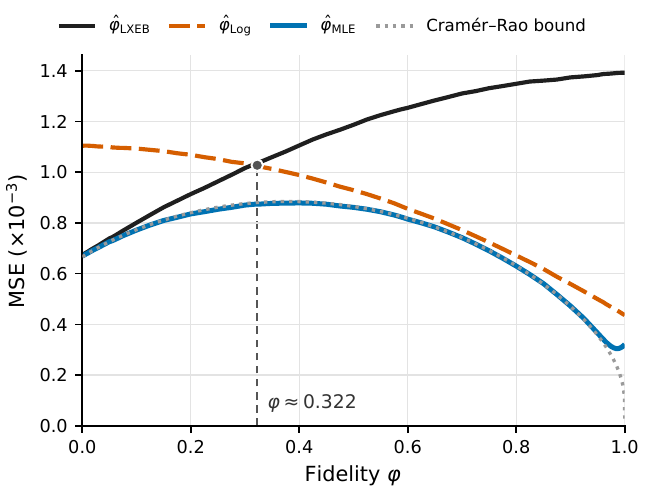}
\caption{MSE of $\philxeb$ (black), $\philog$ (vermillion, dashed), and $\phiml$ (blue) versus the fidelity $\varphi$ at sample size $n=1500$, computed from circuit simulation ($q=20$ qubits, depth $d=10$) with $10^5$ replications per fidelity.
The gray dotted line is the Cram\'{e}r--Rao bound $1/\{n\FI(\varphi)\}$.
The gray dot marks $\varphi\approx0.322$, where the theoretical variances of $\philxeb$ and $\philog$ are equal.}
\label{fig:estimation}
\end{figure}

We first compare the MSE of the three estimators in Table~\ref{tab:estimators} across different fidelities (Figure~\ref{fig:estimation}).
Rinott et al.~\cite[Fig.~1]{rinott2022statistical} compared the asymptotic variances of $\philxeb$ and the MLE for $\varphi\le1/2$, we add $\philog$ and cover the whole range $0\le\varphi\le1$.
The fidelity grid has spacing $0.025$ on $[0,1]$, refined to $0.005$ on $[0,0.075]$ and $[0.95,1]$.
We also plot the Cram\'er--Rao (CR) bound $1/\{n\FI(\varphi)\}$, the lowest variance attainable by an unbiased estimator.

Consistent with Section~\ref{sec:estimation}, the MLE has the smallest MSE over the whole range of $\varphi$.
At $\varphi=0$ its MSE equals that of $\philxeb$.
The MSE curves of $\philxeb$ and $\philog$ cross at $\varphi=(\pi^2/6-1)/2\approx0.322$, where their variances in Table~\ref{tab:estimators} are equal.

Near $\varphi=1$ the MSE of the MLE departs from the CR bound.
The CR bound tends to zero as $\varphi\uparrow1$ because the Fisher information diverges at the endpoint, $\FI(1)=\infty$ by \eqref{eq:infinite-information}, whereas the MSE of the MLE levels off at about $3\times10^{-4}$.

\subsection{Hypothesis Testing}
\label{sec:testing}

We next compare the five hypothesis tests of Section~\ref{sec:testing-procedures}.
We choose three fidelities $\varphi_1$ for the honest server.
The values $\varphi_1=0.32$ and $0.586$ match the fidelities reported for certified randomness experiments on the Quantinuum H2-1~\cite{liu2025certified} and Helios~\cite{liu2025amplification} processors, and $\varphi_1=0.97$ represents a future device with much higher fidelity.
We choose $\varphi_0$ by \eqref{eq:phi0-choice} with $\alpha=0.01$, $n_0=1500$, and target $\beta=0.5$, $0.1$, or $0.01$.
We use $\alpha=0.01$ instead of a value as small as the soundness parameter $\varepsilon_{\mathrm{sou}}=10^{-6}$ of~\cite{liu2025certified}, since our $10^5$ Monte Carlo replications cannot estimate the critical value at such a small $\alpha$.
Samples under $H_0$ are drawn at the boundary $\varphi=\varphi_0$ of the null hypothesis, and samples under $H_1$ at $\varphi=\varphi_1$.
The critical value of each test is the Monte Carlo estimate of the $(1-\alpha)$ quantile of its statistic under $\varphi=\varphi_0$, so all tests are compared at the same Type~I error probability $\alpha$ at $\varphi_0$.
For the LXEB, logarithmic, score, and GLRT tests, this probability is also the size of the test over $H_0$ (Section~\ref{sec:testing-procedures}).
Section~\ref{sec:testing-roc} compares the ROC curves of the tests at $n=1500$ for each combination of $\varphi_1$ and $\beta$.
Section~\ref{sec:sample-efficiency} fixes $\varphi_0$ at its value for $\beta=0.1$ and compares the smallest sample size at which each test reaches a target power at $\alpha=0.01$.
\subsubsection{ROC Curves}
\label{sec:testing-roc}

\begin{figure}[htbp!]
\centering
\includegraphics[width=\linewidth]{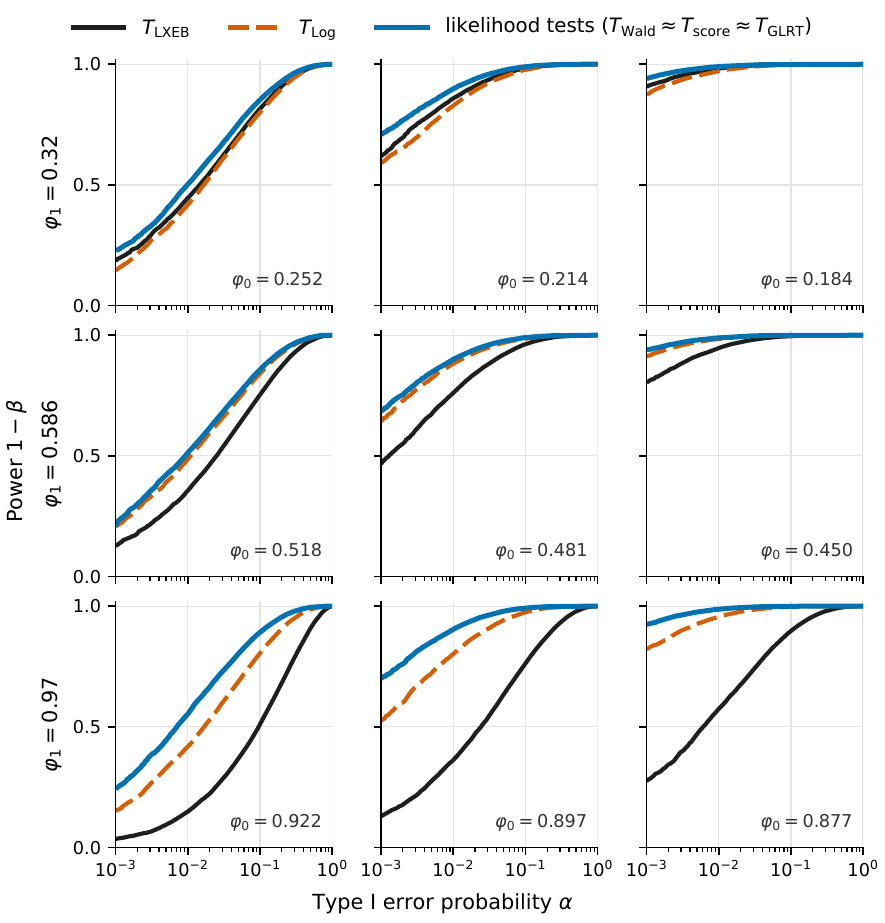}
\caption{ROC curves of the tests of \eqref{eq:unified-hypothesis} at $n=1500$, computed from circuit simulation ($q = 20$ qubits, depth $d = 10$) with $10^5$ batches per hypothesis.
Rows fix the fidelity $\varphi_1$ of the honest server, and each panel shows the reference fidelity $\varphi_0$ given by \eqref{eq:phi0-choice} (Section~\ref{sec:testing}), which decreases from left to right.
Samples under $H_0$ are drawn at $\varphi=\varphi_0$ and samples under $H_1$ at $\varphi=\varphi_1$.
The Type~I error probability $\alpha$ at $\varphi_0$ is on a logarithmic axis.
The Wald, score, and GLRT tests are drawn as one curve (blue), since for $\alpha\leq0.4$ their power differs by at most $0.016$.
In the protocol, $\alpha$ is the probability that samples from an adversary with fidelity $\varphi_0$ are certified, and the power is the probability that samples from the honest server are certified.}
\label{fig:roc}
\end{figure}

Figure~\ref{fig:roc} shows the ROC curve of each test statistic $T$.
Each critical value $c$ defines a test that rejects $H_0$ when $T>c$, and the ROC curve plots the power $\Prob_{\varphi_1}(T>c)$ of this test against its Type~I error probability $\alpha=\Prob_{\varphi_0}(T>c)$ as $c$ varies, with $\varphi_0$ held fixed.
A higher curve is better, because it gives more power at the same $\alpha$.
In the framework of the protocol, the Type~I error probability is the probability of accepting an adversary with fidelity $\varphi_0$, and the power is the probability of accepting the honest server.
Higher power at the same $\alpha$ thus means accepting the honest server more often under the same security requirement, and hence producing certified random bits more efficiently.
The Wald, score, and GLRT curves nearly coincide, and their common curve is the highest in every panel, as Section~\ref{sec:local-efficiency} predicts. The advantage of these likelihood-based tests over the LXEB test is small at $\varphi_1=0.32$ and grows with $\varphi_1$.
Consistent with Section~\ref{sec:local-efficiency}, the logarithmic test outperforms the LXEB test only when $\varphi_0>0.322$, that is, at $\varphi_1=0.586$ and $0.97$.
Both patterns follow the estimation results of Section~\ref{sec:estimation-results}, since by \eqref{eq:local-power} the local power of each test is determined by the efficiency $e_T$ of its estimator at $\varphi_0$.
Increasing the target power $1-\beta$ lowers $\varphi_0$ and raises the power of every test, but leaves their ordering unchanged.

By the choice \eqref{eq:phi0-choice} of $\varphi_0$, the asymptotic normality \eqref{eq:asymptotic-normality} of the MLE predicts that the likelihood-based tests at $n=n_0$ have power $1-\beta$ at $\alpha=0.01$. Their simulated power at $\alpha=0.01$ is within $0.015$ of $1-\beta$ in every panel except $\varphi_1=0.97$, $\beta=0.5$, where it is $0.55$.
The normal approximation on which the choice of $\varphi_0$ relies is therefore accurate at $n=1500$, except when $\varphi_0$ is close to one ($\varphi_0=0.922$ in that panel), as noted in Section~\ref{sec:wald-test}.

\subsubsection{Sample Efficiency}
\label{sec:sample-efficiency}
\begin{figure}[htbp!]
\centering
\includegraphics[width=\linewidth]{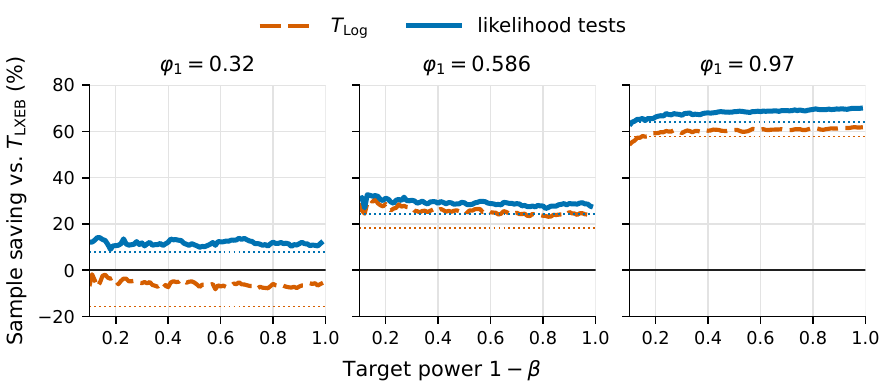}
\caption{Sample saving of the logarithmic test (vermillion, dashed) and the likelihood-based tests (blue) relative to the LXEB test, $1-n_T/n_{\mathrm{LXEB}}$, as a function of the target power $1-\beta$ at $\alpha=0.01$.
Here $n_T$ is the smallest sample size at which test $T$ attains the target power.
Panels fix the fidelity $\varphi_1$ of the honest server, and the reference fidelity is given by \eqref{eq:phi0-choice} with $\alpha=0.01$, $\beta=0.1$, and $n_0=1500$, which gives $\varphi_0=0.214$, $0.481$, and $0.897$, as in the middle column of Figure~\ref{fig:roc}.
Dotted lines show the saving predicted by \eqref{eq:sample-size}.
The likelihood-based tests are represented by the score test.
Results are computed from circuit simulation ($q = 20$ qubits, depth $d = 10$) with $10^5$ replications per hypothesis.}
\label{fig:saving}
\end{figure}

Under a given security requirement, that is, a given significance level $\alpha$, the number of samples a test needs to reach a target power determines its classical verification cost. We therefore analyze the sample efficiency of the tests through the fraction of samples they save relative to the LXEB test, plotted against the target power.
Specifically, for each test $T$, let $n_T$ be the smallest sample size at which $T$ attains power $1-\beta$ at $\alpha=0.01$.
We estimate the power of each test on a grid of sample sizes and read off $n_T$ for target powers from $0.1$ to $0.99$.
Figure~\ref{fig:saving} shows this sample saving, $1-n_T/n_{\mathrm{LXEB}}$, for the logarithmic and likelihood-based tests.
A positive saving means that $T$ reaches the target power with fewer verified samples than the LXEB test.
Table~\ref{tab:saving} lists the sample sizes $n_T$ at the target powers $0.5$, $0.9$, and $0.99$.

The score test represents the likelihood-based tests, since their powers nearly coincide (Section~\ref{sec:testing-roc}).
The likelihood-based tests need the fewest samples in every setting, and their saving grows with $\varphi_1$.
At the target power $0.9$ they need $1490$--$1498$ samples, close to $n_0=1500$, consistent with Section~\ref{sec:testing-roc}. The logarithmic test needs more samples than the LXEB test at $\varphi_1=0.32$ and fewer at $\varphi_1=0.586$ and $0.97$, in line with the threshold $\varphi_0>0.322$ of Section~\ref{sec:local-efficiency}. By \eqref{eq:sample-size}, $n_T/n_{\mathrm{LXEB}}\approx e_{\mathrm{LXEB}}/e_T$ for every $\beta$, so each saving should depend little on the target power. Indeed, Table~\ref{tab:saving} shows that each saving varies by at most $2.5$ percentage points across the three target powers.
The dotted lines show this predicted saving $1-e_{\mathrm{LXEB}}/e_T$, evaluated at $\varphi_0$.
The simulated saving exceeds this local prediction in every panel, by up to about $10$ percentage points.

\begin{table}[htbp!]
\centering
\caption{Smallest sample size at which each test attains power $1-\beta$ at $\alpha=0.01$, in the setting of Figure~\ref{fig:saving}. The smallest value in each row is in bold.}
\label{tab:saving}
\begin{tabular}{ccrrr}
\toprule
$\varphi_1$ & $1-\beta$ & LXEB & Logarithmic & Likelihood-based \\
\midrule
\multirow{3}{*}{$0.32$}  & $0.5$  & 702 & 739 & \textbf{625} \\
                         & $0.9$  & 1687 & 1805 & \textbf{1493} \\
                         & $0.99$ & 2872 & 3026 & \textbf{2512} \\
\midrule
\multirow{3}{*}{$0.586$} & $0.5$  & 876 & 648 & \textbf{620} \\
                         & $0.9$  & 2094 & 1567 & \textbf{1490} \\
                         & $0.99$ & 3444 & 2630 & \textbf{2504} \\
\midrule
\multirow{3}{*}{$0.97$}  & $0.5$  & 2100 & 828 & \textbf{661} \\
                         & $0.9$  & 4929 & 1905 & \textbf{1498} \\
                         & $0.99$ & 8115 & 3101 & \textbf{2426} \\
\bottomrule
\end{tabular}
\end{table}

\subsection{Validation on Experimental Data from Quantum Hardware}
\label{sec:real-data}

\begin{figure}[htbp!]
\centering
\includegraphics[width=0.6\linewidth]{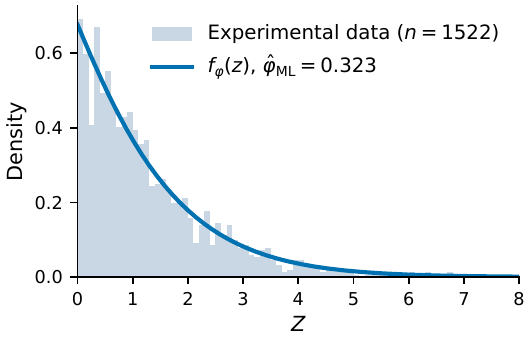}

\vspace{0.2cm}

\includegraphics[width=\linewidth]{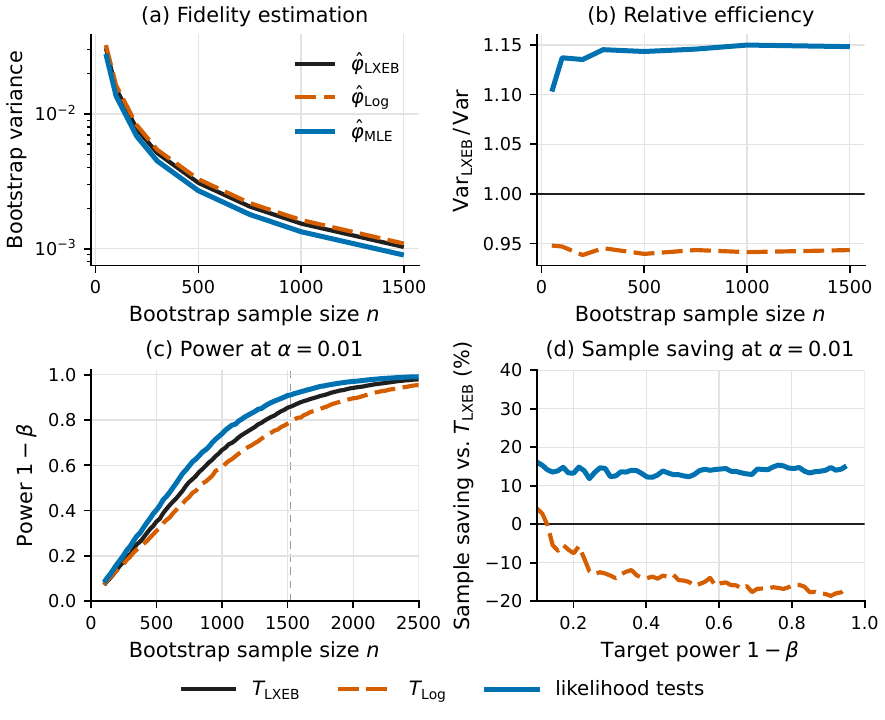}
\caption{Analysis of the experimental data of Liu et al.~\cite{liu2025certified} ($\varphi \approx 0.32$, 1522 samples), with $10^5$ bootstrap resamples per point.
\textbf{Top:} empirical distribution versus the fitted mixture for $\phiml = 0.323$.
\textbf{(a)}~Bootstrap variance and \textbf{(b)}~relative efficiency (LXEB baseline) of $\philxeb$ (black), $\philog$ (vermillion, dashed), and $\phiml$ (blue).
\textbf{(c)}~Power at $\alpha = 0.01$ against the sample size $n$ and \textbf{(d)}~sample saving relative to the LXEB test, $1-n_T/n_{\mathrm{LXEB}}$, against the target power, for the LXEB test (black), the logarithmic test (vermillion, dashed), and the likelihood-based tests (blue, represented by the score test).
In (c) and (d), samples under $H_1$ are bootstrap resamples of the experimental data and samples under $H_0$ are drawn from the fidelity mixture model at $\varphi=\varphi_0$, with $\varphi_0=0.214$ given by \eqref{eq:phi0-choice} for $\varphi_1=0.32$, $\alpha=0.01$, $\beta=0.1$, and $n_0=1500$.
The gray dashed line in (c) marks the size of the dataset, $n=1522$.}
\label{fig:stage3}
\end{figure}

We validate our findings using the publicly available experimental data from Liu et al.~\cite{liu2025certified}, obtained from a 56-qubit Quantinuum H2-1 trapped-ion quantum processor.
The dataset contains 1522 sample scores $Z_i=2^{56}p_{\mathrm{ideal}}(x_i)$ from the validation subset, where the ideal output probabilities $p_{\mathrm{ideal}}(x_i)$ were computed via tensor network contraction on multiple supercomputers.
On this dataset, the LXEB estimate is $\philxeb=0.320$ with asymptotic $95\%$ confidence interval $[0.257,0.382]$, and the MLE is $\phiml=0.323$ with asymptotic $95\%$ confidence interval $[0.266,0.381]$, which is about $7\%$ narrower.
Figure~\ref{fig:stage3}(top) shows that the empirical distribution of the $Z_i$ agrees closely with the mixture density at $\phiml=0.323$, so the mixture model describes the output of this 56-qubit device well.

To compare the estimators and the tests, we draw bootstrap batches of size $n$ with replacement from the 1522 real device samples.
The true fidelity of the device is unknown, so we compare the estimators by their variances over the bootstrap batches.
For the tests, the bootstrap batches serve as samples from the honest server under $H_1$.
Samples under $H_0$ are drawn from the mixture model at $\varphi_0=0.214$, given by \eqref{eq:phi0-choice} with $\varphi_1=0.32$, $\alpha=0.01$, $\beta=0.1$, and $n_0=1500$ as in Section~\ref{sec:sample-efficiency}, since no experimental data at this fidelity are available.

The estimation results in Figure~\ref{fig:stage3}(a)-(b) are consistent with the circuit simulation results in the previous sections.
The MLE has the smallest variance, and the variance of $\philxeb$ is about $1.15$ times that of the MLE, close to the asymptotic value $1/\mathrm{ARE}(\philxeb,\phiml)\approx1.16$ at $\varphi=0.32$.
The testing results in Figure~\ref{fig:stage3}(c)-(d) are consistent with the simulations as well.
The likelihood-based tests have the highest power at every $n$, and they need about $14\%$ fewer samples than the LXEB test to reach the same power.
At $n=1500$ their power is $0.908$, close to $1-\beta=0.9$.
As hardware fidelities increase beyond $\varphi\approx0.32$, the advantage of the likelihood-based methods will become more substantial (Sections~\ref{sec:estimation-results} and~\ref{sec:testing}).

\section{Conclusion and Discussion}
\label{sec:discussion}

In this work, we revisited the verification process of certified randomness protocols from a statistical perspective. To this end, we formulated this verification as a one-sided composite hypothesis test on the fidelity parameter $\varphi$, and further showed that no uniformly most powerful test exists. This motivated us to seek more powerful tests. Then we proposed a logarithmic test based on the logarithmic estimator of the fidelity~\cite{boixo2018characterizing,rinott2022statistical}, and the Wald, score, and generalized likelihood ratio tests based on the maximum likelihood estimator. We further analyzed the asymptotic efficiency of these tests theoretically, and showed that their advantage over the standard LXEB test is substantially larger in the boundary case $\varphi_0=1$. Finally, we numerically demonstrated that, at the same
significance level, the proposed tests are more powerful than the LXEB test and
therefore require fewer verification samples under the protocol setting of
Liu et al.~\cite{liu2025certified}.

Our analysis has several limitations. First, all proposed tests are derived
under the fidelity mixture  model and the Porter--Thomas distribution of ideal
output probabilities. Although both are widely adopted in the analysis of RCS
experiments~\cite{boixo2018characterizing,arute2019quantum,liu2025certified},
they may fail in certain regimes, for example in the strong-noise
regime where LXEB no longer tracks fidelity~\cite{morvan2024phase}. Second, we
considered only adversaries that mix quantum samples with classically
simulated ones, as in Liu et al.~\cite{liu2025certified}, and more general attack strategies, such as those
involving postselection, may require different considerations. Third, owing to
limited computational resources, our numerical validation relies on relatively
small-scale circuit simulations and on publicly available data collected from
a real quantum device by Liu et al.~\cite{liu2025certified} only. A more
comprehensive validation at larger scales and on additional quantum hardware is
left for future work.

Several directions remain for future work. First, incorporating the proposed
tests into the soundness analysis of certified randomness protocols would
translate their power advantage into guarantees on the certified entropy.
Second, extending the analysis to more general adversary models, such as those
involving postselection, would broaden the security guarantees of the proposed
tests. In practice, since classical verification is the main computational
bottleneck of RCS-based certified randomness, more powerful tests can directly
reduce its cost. More broadly, our results suggest that the statistical
procedures commonly used in RCS analyses~\cite{arute2019quantum,morvan2024phase,liu2025certified},
which largely rely on LXEB, may not be optimal, and that revisiting them
from a statistical perspective is worthwhile.

\section*{Author contributions}
J.L.\ and X.Y.\ conceived the idea, supervised the project, and revised the manuscript. R.S.\ developed the theory. D.S.\ and R.S.\ jointly wrote the code, performed the experiments, and wrote the manuscript. ChatGPT (OpenAI) and Claude (Anthropic) were used to polish the text, to assist with coding, and to check derivations and references.

\begin{acknowledgments}
X.Y.\ was supported by the National Science Foundation CAREER DMS-2143915 and DMS-2608763.
J.L.\ was supported by National Science Foundation DMS-2310764, DMS-2412030, and DMS-2515687.
Computational resources were provided by the Sol high-performance computing cluster at Lehigh University.
\end{acknowledgments}

\bibliographystyle{quantum}
{\hbadness=1500
\bibliography{references}
}

\appendix

\section{Circuit Architecture and Simulation Details}
\label{app:circuit}

\subsection{Circuit Structure}
\label{app:circuit-structure}

Our random quantum circuits have the same structure as the challenge circuits of Liu et al.~\cite{liu2025certified}.
Each circuit on $q$ qubits with depth $d$ consists of $d$ layers of two-qubit entangling gates (ZZ interactions with phase $\pi/4$) applied to pairs of qubits determined by the connectivity topology.
Each of these layers is preceded by a layer of random single-qubit gates (drawn independently from the Haar measure on SU(2)) on every qubit.

\begin{figure}[htbp!]
\centering
\includegraphics[width=0.85\linewidth]{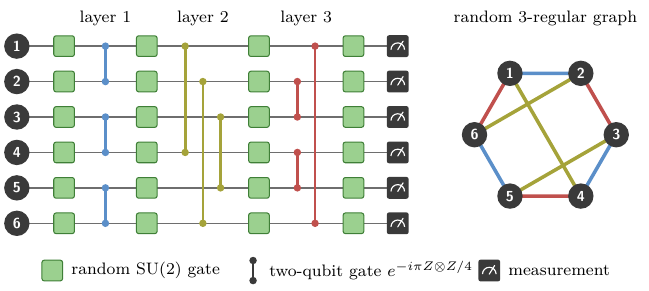}
\caption{Circuit structure for $q=6$ qubits and depth $d=3$, adapted from Fig.~1c of Ref.~\cite{liu2025certified}.
The circuit consists of $d$ layers of two-qubit gates $e^{-i\pi Z\otimes Z/4}$ on disjoint pairs of qubits, alternating with $d+1$ layers of random SU(2) gates on all qubits, and every qubit is measured at the end.
The pairs are the edges of a random 3-regular graph (right), and each color class of its edge coloring forms one layer.
The experiments use $q=20$ and $d=10$.}
\label{fig:circuit-structure}
\end{figure}

The topology is generated using an all-to-all edge coloring: we construct a random $d$-regular graph on $q$ vertices and find a proper edge coloring with $d$ colors using integer programming (Gurobi).
Each color class defines one layer of two-qubit gates, ensuring that no qubit participates in more than one gate per layer.
After the last two-qubit layer, a final layer of random single-qubit gates is applied.
Figure~\ref{fig:circuit-structure} illustrates this structure for $q=6$ and $d=3$.
The circuit is then decomposed into native gates using the Pytket compiler (DecomposeBoxes, SquashTK1, DecomposeTK2).

For the experiments in this paper, we use $q = 20$ qubits and depth $d = 10$.
The ideal output distribution $\{p(x)\}_{x \in \{0,1\}^q}$ is computed exactly via statevector simulation using Qiskit.

\subsection{Validation of the Porter--Thomas assumption}
\label{app:pt-validation}

\begin{figure}[htbp!]
\centering
\includegraphics[width=\linewidth]{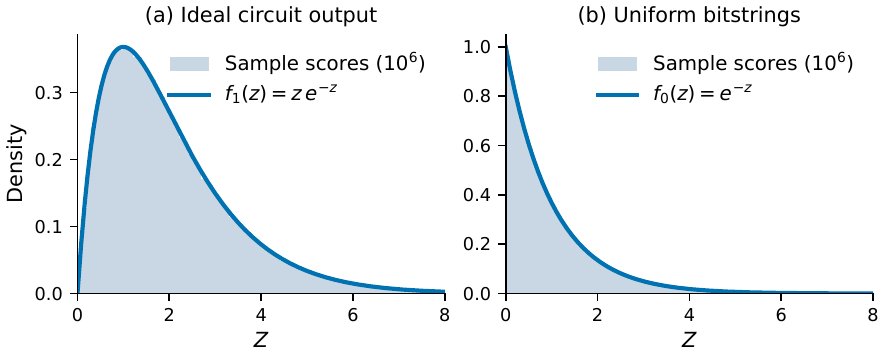}
\caption{Empirical validation of the Porter--Thomas assumption for a 20-qubit random circuit with depth $d=10$ ($10^6$ samples).
(a)~Sample scores of bitstrings drawn from the ideal circuit output match $f_1=\mathrm{Gamma}(2,1)$ (empirical mean $\bar{Z} = 2.007$).
(b)~Sample scores of uniformly random bitstrings match $f_0=\mathrm{Exp}(1)$ (empirical mean $\bar{Z} = 1.001$).
This confirms that the mixture model of Definition~\ref{def:mixture} accurately describes circuit-level sampling at $q=20$.}
\label{fig:pt-validation}
\end{figure}

We verify that our circuit implementation produces output distributions consistent with the Porter--Thomas prediction.
Figure~\ref{fig:pt-validation} shows histograms of sample scores $Z_i = N \cdot p(x_i)$ from a 20-qubit random circuit ($d = 10$, $10^6$ samples), compared against the theoretical densities.
When bitstrings are sampled from the ideal circuit output, the empirical distribution of $Z_i$ closely matches $\mathrm{Gamma}(2,1)$ (the size-biased Porter--Thomas distribution).
When bitstrings are drawn uniformly at random, $Z_i$ matches $\mathrm{Exp}(1)$ (the Porter--Thomas distribution).
This confirms that the mixture model of Definition~\ref{def:mixture} is a faithful description of our simulated circuits.

\subsection{Global depolarizing noise model}
\label{app:noise}

A key property of random quantum circuits is that, when averaged over the circuit ensemble, the effect of a broad class of noise channels on the LXEB score is equivalent to that of a global depolarizing channel~\cite{arute2019quantum}.
Intuitively, the randomness of the circuit gates ``twirls'' any structured noise into an effective depolarizing channel.
This was established in the supplementary material of the Google quantum supremacy experiment~\cite{arute2019quantum} and further used in the certified randomness analysis of Liu et al.~\cite{liu2025certified}.

Under this effective noise model, the noisy output state is
\begin{equation}
    \rho_\varphi
    = \varphi \lvert\psi\rangle\langle\psi\rvert
      + (1-\varphi)\frac{I}{N},
\end{equation}
where \(\lvert\psi\rangle\) is the ideal circuit output state,
\(I/N\) is the maximally mixed state, and
\(\varphi\in[0,1]\) is the weight of the ideal state. Using the
squared fidelity convention, the fidelity of \(\rho_\varphi\)
with respect to \(\lvert\psi\rangle\) is
\begin{equation}
    \langle\psi\rvert \rho_\varphi \lvert\psi\rangle
    = \varphi + \frac{1-\varphi}{N}.
\end{equation}
Thus, \(\varphi\) approximates the output-state fidelity for large
\(N\). We refer to \(\varphi\) as the fidelity parameter. Measuring \(\rho_\varphi\) in the computational basis gives
\begin{equation}
\label{eq:depolarize}
    p_{\mathrm{noisy}}(x)
    = \varphi p_{\mathrm{ideal}}(x)
      + \frac{1-\varphi}{N},
\end{equation}
where \(p_{\mathrm{ideal}}(x)=|\langle x\mid\psi\rangle|^2\).
Equivalently, a bitstring \(X\) is drawn from the ideal output
distribution with probability \(\varphi\) and uniformly over
bitstrings with probability \(1-\varphi\). Under the
Porter--Thomas approximation, the term
\(Z=N p_{\mathrm{ideal}}(X)\) follows
\(\mathrm{Gamma}(2,1)\) in the ideal sampling case and
\(\mathrm{Exp}(1)\) in the uniform sampling case. Mixing these two
distributions with the same weights gives the density
\(f_\varphi\) in Definition~\ref{def:mixture}.
The global depolarizing model is therefore not merely a simplifying assumption but a consequence of the structure of random circuits.
It is most accurate when the circuit is sufficiently deep and the noise is approximately Markovian.
For shallow circuits, structured circuit families, or strongly correlated noise, deviations from this model may arise~\cite{dalzell2024random}, studying the robustness of our results under such conditions is an important direction for future work.

\section{Proofs and Technical Derivations}
\label{Appendix}
\subsection{No UMP test exists}
\label{app:noump}

We first prove the property that if a
test rejects $H_0$ when $T(Z_1,\dots,Z_n)>c$, where $T$ is nondecreasing in each
$Z_i$, then $\Prob_\varphi(\text{reject }H_0)$ is nondecreasing in $\varphi$,
and hence
\[
\sup_{\varphi\le\varphi_0}\Prob_\varphi(\text{reject }H_0)
=\Prob_{\varphi_0}(\text{reject }H_0).
\]
The cumulative distribution function of \eqref{eq:fidelity-mixture} is
$F_\varphi(z)=1-e^{-z}(1+\varphi z)$ for $z>0$, and
$\partial F_\varphi(z)/\partial\varphi=-ze^{-z}<0$, so
$F_{\varphi'}(z)\le F_\varphi(z)$ for all $z$ whenever $\varphi<\varphi'$.
Fix $\varphi<\varphi'$ and generate samples under both values from the same
uniform variables, so that the two samples can be compared observation by
observation. Since $F_\varphi$ is continuous and strictly increasing, when $V$ is uniform on
$(0,1)$, $F_\varphi^{-1}(V)$ has distribution function $F_\varphi$, because
$\Prob\{F_\varphi^{-1}(V)\le z\}=\Prob\{V\le F_\varphi(z)\}=F_\varphi(z)$.
Moreover, $F_{\varphi'}^{-1}(v)\ge F_\varphi^{-1}(v)$ for every $v\in(0,1)$,
since $z=F_\varphi^{-1}(v)$ satisfies $F_{\varphi'}(z)\le F_\varphi(z)=v$. Hence,
with $V_1,\dots,V_n$ i.i.d.\ uniform on $(0,1)$, the samples
$Z_i=F_\varphi^{-1}(V_i)$ and $Z_i'=F_{\varphi'}^{-1}(V_i)$ follow $f_\varphi$
and $f_{\varphi'}$, respectively, and satisfy $Z_i\le Z_i'$ for every $i$. Since
$T$ is nondecreasing in each coordinate,
$T(Z_1,\dots,Z_n)\le T(Z_1',\dots,Z_n')$, so whenever $(Z_1,\dots,Z_n)$ leads to
rejection, so does $(Z_1',\dots,Z_n')$. Taking probabilities gives
$\Prob_\varphi(\text{reject }H_0)\le\Prob_{\varphi'}(\text{reject }H_0)$,
\[
\Prob_\varphi(T>c)=\Prob\{T(Z_1,\dots,Z_n)>c\}
\le\Prob\{T(Z_1',\dots,Z_n')>c\}=\Prob_{\varphi'}(T>c).
\]

We now show that no UMP test exists for $n\ge2$. Fix an alternative
$\varphi_1>\varphi_0$. By the Neyman--Pearson lemma, the most powerful
level-$\alpha$ test of $\varphi_0$ against $\varphi_1$ rejects $H_0$ when
$\Lambda_{\varphi_1}>c_{\varphi_1}$, where
\[
\Lambda_{\varphi_1}
=\prod_{i=1}^n\frac{(1-\varphi_1)+\varphi_1 Z_i}{(1-\varphi_0)+\varphi_0 Z_i}
\]
and the critical value $c_{\varphi_1}$ is chosen so that
$\Prob_{\varphi_0}(\Lambda_{\varphi_1}>c_{\varphi_1})=\alpha$. Each factor of
$\Lambda_{\varphi_1}$ is increasing in $Z_i$, since its derivative equals
$(\varphi_1-\varphi_0)/\{(1-\varphi_0)+\varphi_0Z_i\}^2>0$, so by the property
above this test has size $\alpha$ for the composite null
$H_0:\varphi\le\varphi_0$.

Suppose that a UMP level-$\alpha$ test exists. Because the Neyman--Pearson test
is itself a level-$\alpha$ test of $H_0$, the UMP test is at least as powerful
as the Neyman--Pearson test against $\varphi_1$. On the other hand, since
$\varphi_0$ belongs to $H_0$, the UMP test satisfies
$\Prob_{\varphi_0}(\text{reject }H_0)\le\alpha$, so by the Neyman--Pearson lemma
it is at most as powerful as the Neyman--Pearson test against $\varphi_1$. The two tests therefore have the same power, and by the uniqueness
part of the lemma the UMP test rejects exactly when
$\Lambda_{\varphi_1}>c_{\varphi_1}$. The same argument applies to any other
alternative $\varphi_2>\varphi_0$, so the UMP test would also reject exactly
when $\Lambda_{\varphi_2}>c_{\varphi_2}$. We show that for
$\varphi_1\neq\varphi_2$ these two rejection regions cannot coincide.

Consider $n=2$, and write $s=(Z_1-1)+(Z_2-1)$ and $p=(Z_1-1)(Z_2-1)$. Then, for
$j=1,2$,
$\Lambda_{\varphi_j}=(1+\varphi_j s+\varphi_j^2p)/(1+\varphi_0s+\varphi_0^2p)$
with a positive denominator. In the $(Z_1,Z_2)$-plane,
let
\[
R_j=\{\Lambda_{\varphi_j}>c_{\varphi_j}\}\qquad \text{and}\qquad
C_j=\{\Lambda_{\varphi_j}=c_{\varphi_j}\}
\]
be the rejection region and its boundary curve. In the $(s,p)$-plane, let $L_j$
be the straight line, 
\begin{equation}
(1-c_{\varphi_j})+(\varphi_j-c_{\varphi_j}\varphi_0)\,s
+(\varphi_j^2-c_{\varphi_j}\varphi_0^2)\,p=0.
\label{eq:np-line}
\end{equation}
Then a point
$(Z_1,Z_2)$ lies on $C_j$ if and only if its $(s,p)$ lies on $L_j$.
Suppose $R_1=R_2$. Because each $\Lambda_{\varphi_j}$ is continuous and strictly
increasing in $Z_1$, $C_j$ is the boundary of $R_j$, so $C_1=C_2$. Since $0<\alpha<1$, $\Lambda_{\varphi_1}$ takes values on both sides of
$c_{\varphi_1}$, so by the intermediate value theorem this common curve is
nonempty and contains infinitely many points. Each $(s,p)$ comes from at most two points of $C_1$, namely $(Z_1,Z_2)$ and
$(Z_2,Z_1)$, because $s$ and $s^2-4p=(Z_1-Z_2)^2$ determine $Z_1+Z_2$ and
$|Z_1-Z_2|$. Hence the infinitely many points of $C_1=C_2$ give at least two
distinct points of the $(s,p)$-plane, each lying on both $L_1$ and $L_2$. Two straight lines with two distinct common points are
identical, so $L_1=L_2$ and the coefficients in \eqref{eq:np-line} are
proportional,
\[
1-c_{\varphi_1}=\lambda(1-c_{\varphi_2}),\quad
\varphi_1-c_{\varphi_1}\varphi_0=\lambda(\varphi_2-c_{\varphi_2}\varphi_0),\quad
\varphi_1^2-c_{\varphi_1}\varphi_0^2=\lambda(\varphi_2^2-c_{\varphi_2}\varphi_0^2),
\]
for some $\lambda\neq0$.
Subtracting $\varphi_0$ times the first equation from the second, and
$\varphi_0^2$ times the first from the third, gives
\[
\varphi_1-\varphi_0=\lambda(\varphi_2-\varphi_0),\qquad
\varphi_1^2-\varphi_0^2=\lambda(\varphi_2^2-\varphi_0^2).
\]
Dividing the second identity by the first gives
$\varphi_1+\varphi_0=\varphi_2+\varphi_0$, that is, $\varphi_1=\varphi_2$, a
contradiction.

For $n>2$, fixing $Z_3,\dots,Z_n$ only multiplies each likelihood ratio by a
positive constant, and therefore only changes its critical value. Fix them at
the values of a point on the boundary $\{\Lambda_{\varphi_1}=c_{\varphi_1}\}$,
which is nonempty because $0<\alpha<1$. The resulting curves $C_1=C_2$ in the
$(Z_1,Z_2)$-plane then contain this point, so the two-dimensional argument
applies, with the new critical values in place of $c_{\varphi_1}$ and
$c_{\varphi_2}$. Thus distinct alternatives cannot have a common
Neyman--Pearson rejection region, and no UMP test exists.

\subsection{Endpoint tail asymptotics}
\label{app:endpoint}

Throughout, $Z\sim\operatorname{Gamma}(2,1)$ with $F_1(z)=1-e^{-z}(1+z)$,
which is the law of $Z$ under $\varphi=1$, and $Y=Z^{-1}-1$.

\paragraph{Tail of $Y$.}
For $y>0$,
\begin{equation}
\Prob_1(Y>y)
=\Prob_1\!\left(Z<\frac{1}{1+y}\right)
=F_1\!\left(\frac{1}{1+y}\right),
\label{eq:Y-tail-exact}
\end{equation}
and since $F_1(z)=z^2/2+o(z^2)$ as $z\downarrow0$,
\begin{equation}
\Prob_1(Y>y)\sim\frac{1}{2y^2},\qquad y\to\infty.
\label{eq:Y-tail}
\end{equation}
The tail index is thus exactly two, so $\E_1[Y^2]=\infty$ while
$\E_1[|Y|]<\infty$.

\paragraph{Truncated second moment.}
The left tail is bounded, since $Y>-1$. For the right tail, integration by
parts together with \eqref{eq:Y-tail} gives
\begin{align}
\E_1\bigl[Y^2\mathbf{1}\{0<Y\leq x\}\bigr]
&=2\int_0^xy\,\Prob_1(Y>y)\,\dd y-x^2\Prob_1(Y>x)
\nonumber\\
&\sim\int_1^x\frac{\dd y}{y}
=\log x,
\end{align}
which establishes \eqref{eq:truncated-variance-asymptotic}. Substituting into
$a_n^2=nL(a_n)$ yields $a_n^2\sim n\log a_n\sim\tfrac12n\log n$, i.e.\
\eqref{eq:an-asymptotic}.
More precisely, for $x\geq1$ (so that $|Y|\leq x$ iff $Y\leq x$), direct integration gives $L(x)=\Gamma(0,\varepsilon)-(1-\varepsilon)e^{-\varepsilon}$ with $\varepsilon=1/(1+x)$, where $\Gamma(0,\cdot)$ is the upper incomplete gamma function; hence $L(x)=\log x-(1+\gamma)+o(1)$.

\paragraph{Domain of attraction of the normal law.}
Because $L$ is slowly varying, $Y$ lies in the domain of attraction of the
normal law \cite[Chapters~IX and~XVII]{feller1971introduction}, and with $a_n$ as above,
\begin{equation}
\Delta_n=\frac{1}{a_n}\sum_{i=1}^nY_i\overset{d}{\longrightarrow}\Normal(0,1),
\qquad
\frac{1}{a_n^2}\sum_{i=1}^nY_i^2\overset{p}{\longrightarrow}1.
\label{eq:generalized-clt}
\end{equation}
The summands are asymptotically negligible: for every $\varepsilon>0$,
\begin{equation}
n\Prob_1(|Y|>\varepsilon a_n)
\sim\frac{n}{2\varepsilon^2a_n^2}
\sim\frac{1}{\varepsilon^2\log n}\longrightarrow0,
\label{eq:max-negligible}
\end{equation}
so that
\begin{equation}
\max_{1\leq i\leq n}\frac{|Y_i|}{a_n}\overset{p}{\longrightarrow}0.
\label{eq:max-ratio-zero}
\end{equation}
To verify the second limit in \eqref{eq:generalized-clt}, note that by
\eqref{eq:max-negligible} with $\varepsilon=1$,
$\sum_{i=1}^nY_i^2=\sum_{i=1}^nY_i^2\mathbf{1}\{|Y_i|\le a_n\}$ with
probability tending to one. The truncated sum has mean $nL(a_n)=a_n^2$ and,
since $\E_1[Y^4\mathbf{1}\{|Y|\le x\}]\le4\int_0^xy^3\Prob_1(|Y|>y)\,\dd y=O(x^2)$
by \eqref{eq:Y-tail}, variance $O(na_n^2)=o(a_n^4)$. Chebyshev's inequality
completes the argument.
\paragraph{Proof of Theorem~\ref{thm:endpoint}(i).}
Write $\log(1+x)=x-x^2/2+\rho(x)$, where $|\rho(x)|\leq C|x|^3$ for $|x|\leq1/2$. For $\varphi=1-g/a_n$, so that $1-\varphi=g/a_n$, \eqref{eq:endpoint-loglikelihood-ratio} gives
\begin{equation}
\ell_n(1-g/a_n)-\ell_n(1)
=\frac{g}{a_n}\sum_{i=1}^nY_i
-\frac{g^2}{2a_n^2}\sum_{i=1}^nY_i^2
+r_n(g),
\label{eq:endpoint-taylor-expansion}
\end{equation}
and on the event $\{\max_{1\leq i\leq n}g|Y_i|/a_n\leq1/2\}$, whose probability tends to one by \eqref{eq:max-ratio-zero},
\[
|r_n(g)|
\leq C\left(\max_{1\leq i\leq n}\frac{|gY_i|}{a_n}\right)
\left(\frac{g^2}{a_n^2}\sum_{i=1}^nY_i^2\right).
\]
By \eqref{eq:max-ratio-zero} the first factor is $o_p(1)$ and by
\eqref{eq:generalized-clt} the second is $O_p(1)$, uniformly for $g$ in a
compact set, so $r_n(g)=o_p(1)$. Combining with \eqref{eq:generalized-clt}
gives \eqref{eq:nonregular-lan}. \qed

\paragraph{Proof of Theorem~\ref{thm:endpoint}(ii).}
By the concavity of $\ell_n$, $\Tglrt=2\sup_{\varphi_{0,n}\leq\varphi\leq1}\{\ell_n(\varphi)-\ell_n(\varphi_{0,n})\}$ (Section~\ref{sec:glrt}). Writing $\varphi=1-g/a_n$ and $G_n(g)=\ell_n(1-g/a_n)-\ell_n(1)$, this becomes
\[
\Tglrt=2\sup_{0\leq g\leq h}\bigl\{G_n(g)-G_n(h)\bigr\}.
\]
Under $\varphi=1$, part~(i) holds uniformly on the compact set $[0,h]$, so
\begin{equation}
\Tglrt=\tau_h(\Delta_n)+o_p(1),
\qquad
\tau_h(\delta)
=2\sup_{0\leq g\leq h}\Bigl\{g\delta-\frac{g^2}{2}\Bigr\}-\bigl(2h\delta-h^2\bigr)
=\begin{cases}
h^2-2h\delta, & \delta\leq0,\\
(h-\delta)^2, & 0<\delta<h,\\
0, & \delta\geq h.
\end{cases}
\label{eq:endpoint-glrt-tau}
\end{equation}
The function $\tau_h$ is continuous, and it is strictly decreasing on $(-\infty,h]$.
Under $\varphi=1$, part~(i) also gives $\log(\dd\Prob_{\varphi_{0,n}}/\dd\Prob_1)=G_n(h)=h\Delta_n-h^2/2+o_p(1)\overset{d}{\to}\Normal(-h^2/2,h^2)$. By Le~Cam's first lemma~\cite[Chapter~6]{vaart1998asymptotic}, the laws of $(Z_1,\dots,Z_n)$ under $\varphi=\varphi_{0,n}$ and under $\varphi=1$ are mutually contiguous, so \eqref{eq:endpoint-glrt-tau} also holds under $\varphi=\varphi_{0,n}$, and Le~Cam's third lemma gives $\Delta_n\overset{d}{\to}\Normal(h,1)$ under $\varphi=\varphi_{0,n}$.
With $V\sim \Normal(0,1)$, the statistic $\Tglrt$ therefore converges in distribution to $\tau_h(h+V)$ under $\varphi=\varphi_{0,n}$ and to $\tau_h(V)$ under $\varphi=1$.
Because $\tau_h$ is strictly decreasing on $(-\infty,h]$ and $\alpha<1/2$, the $(1-\alpha)$-quantile of $\tau_h(h+V)$ is $\tau_h(h-z_{1-\alpha})>0$, which equals $c_\alpha(h)$ in \eqref{eq:endpoint-glrt-limit}. The distribution function of $\tau_h(h+V)$ is continuous and strictly increasing on $(0,\infty)$, so the finite-sample critical values converge to $c_\alpha(h)$, and the power at $\varphi=1$ converges to
\[
\Prob\{\tau_h(V)>c_\alpha(h)\}
=\Prob(V<h-z_{1-\alpha})
=1-\Phi(z_{1-\alpha}-h). \qed
\]

\paragraph{Proof of Theorem~\ref{thm:endpoint}(iii).}
Let $\sigma^2(\varphi)=1+2\varphi-\varphi^2=2-(1-\varphi)^2$ by \eqref{eq:variance-phi}. For any sequence $\varphi_n\to1$, the Lyapunov central limit theorem gives $\sqrt n\{\Txeb-(1+\varphi_n)\}/\sigma(\varphi_n)\overset{d}{\to}\Normal(0,1)$ under $\varphi=\varphi_n$, since $\E_\varphi[Z^3]$ is bounded in $\varphi$ and $\sigma^2(\varphi)\geq1$. Hence the critical value of the LXEB test with $\varphi_0=\varphi_{0,n}$ is $c_{n,\alpha}^{\mathrm{LXEB}}(\varphi_{0,n})=1+\varphi_{0,n}+\{z_{1-\alpha}+o(1)\}\sigma(\varphi_{0,n})/\sqrt n$, and, since $\sigma(\varphi_{0,n})\to\sqrt2=\sigma(1)$, its power at $\varphi=1$ is
\[
\Prob_1\bigl(\Txeb>c_{n,\alpha}^{\mathrm{LXEB}}(\varphi_{0,n})\bigr)
=1-\Phi\Bigl(z_{1-\alpha}-\frac{\sqrt n\,(1-\varphi_{0,n})}{\sqrt2}\Bigr)+o(1).
\]
For $1-\varphi_{0,n}=h/a_n$, $\sqrt n\,(1-\varphi_{0,n})\sim h\sqrt{2/\log n}\to0$, so the power converges to $\alpha$. For $1-\varphi_{0,n}=h/\sqrt n$, it converges to \eqref{eq:endpoint-lxeb-power}.

For the GLRT with $1-\varphi_{0,n}=t_n=h/\sqrt n$, we bound the critical value from above and the statistic from below. By concavity, $\ell_n(\varphi)-\ell_n(\varphi_{0,n})\leq S_n(\varphi_{0,n})(\varphi-\varphi_{0,n})$, so $\Tglrt\leq2t_n\{S_n(\varphi_{0,n})\}_+$. Under $\varphi=\varphi_{0,n}$, $S_n(\varphi_{0,n})$ has mean zero and variance $n\FI(\varphi_{0,n})$, so by Chebyshev's inequality the $(1-\alpha)$-quantile $c_n$ of $\Tglrt$ satisfies $c_n\leq2t_n\{n\FI(\varphi_{0,n})/\alpha\}^{1/2}=2h\{\FI(\varphi_{0,n})/\alpha\}^{1/2}$. Writing \eqref{eq:fisher-information} as $\FI(\varphi)=\int_0^\infty(z-1)^2e^{-z}\{(1-\varphi)+\varphi z\}^{-1}\,\dd z$ and using $(1-\varphi)+\varphi z\geq\{(1-\varphi)+z\}/2$ for $\varphi\geq1/2$ gives $\FI(\varphi)\leq2\log\{1+1/(1-\varphi)\}+2$, hence $c_n=O(\sqrt{\log n})$.
Under $\varphi=1$, taking $\varphi=1$ in the supremum and using $-\log(1+x)\geq-x+\tfrac14x^2\mathbf{1}\{x\leq1\}$ for $x>-1$,
\[
\Tglrt\geq-2\sum_{i=1}^n\log(1+t_nY_i)
\geq-2t_na_n\Delta_n+\frac{t_n^2}{2}Q_n,
\qquad
Q_n=\sum_{i=1}^nY_i^2\mathbf{1}\{|Y_i|\leq1/t_n\}.
\]
Here $t_na_n\sim h\sqrt{\log n/2}$ and $\Delta_n=O_p(1)$, so the first term is $O_p(\sqrt{\log n})$. The variable $Q_n$ has mean $nL(1/t_n)$ and variance at most $nt_n^{-2}L(1/t_n)$, so by \eqref{eq:truncated-variance-asymptotic}, $t_n^2Q_n/2=\tfrac{h^2}{2}L(\sqrt n/h)+O_p(\sqrt{\log n})=\tfrac{h^2}{4}\log n\,\{1+o_p(1)\}$. Hence $\Prob_1(\Tglrt>c_n)\to1$. \qed

\end{document}